\documentclass[11pt, a4paper]{article}

\usepackage[utf8]{inputenc}
\usepackage[T1]{fontenc}
\usepackage{lmodern}
\usepackage{microtype}
\usepackage{amsmath, amsthm, amssymb}
\usepackage{graphicx}
\usepackage{geometry}
\usepackage[numbers, sort&compress]{natbib}
\usepackage{booktabs}
\usepackage{tabularx}
\usepackage[table]{xcolor}
\usepackage[labelfont=bf]{caption}
\usepackage{subcaption}
\usepackage{float}
\usepackage{titlesec}
\usepackage{fancyhdr}
\usepackage{hyperref}

\definecolor{linksharp}{HTML}{1A56DB}
\definecolor{linkgreen}{HTML}{1A6B3C}
\definecolor{linkblue}{HTML}{0050A0}
\definecolor{sectionblue}{HTML}{1F4E79}
\definecolor{subsectionblue}{HTML}{3A7AB5}
\definecolor{goodgreen}{HTML}{16A34A}
\definecolor{badred}{HTML}{DC2626}
\definecolor{txtgreen}{HTML}{15803D}
\definecolor{txtamber}{HTML}{B45309}
\definecolor{txtred}{HTML}{B91C1C}
\newcommand{\good}[1]{{\color{txtgreen}#1}}
\newcommand{\fair}[1]{{\color{txtamber}#1}}
\newcommand{\poor}[1]{{\color{txtred}\boldmath\bfseries #1}}

\hypersetup{
  pdftitle={Geometry-Adapted Spectral Pricing of Two-Asset Knockout Options},
  pdfauthor={Alvin Yadav and S\"oren Petrat},
  colorlinks=true,
  linkcolor=linksharp,
  citecolor=linkgreen,
  urlcolor=linkblue,
}

\fancypagestyle{firstpage}{%
  \fancyhf{}%
  \fancyfoot[L]{\footnotesize\color{black!65}Preprint, \today}%
  \fancyfoot[R]{\footnotesize\thepage}}
\graphicspath{{figures/}}

\titleformat{\section}
  {\normalfont\large\bfseries\color{sectionblue}}{\thesection}{1em}{}
\titleformat{\subsection}
  {\normalfont\normalsize\bfseries\color{subsectionblue}}{\thesubsection}{1em}{}

\numberwithin{equation}{section}
\numberwithin{figure}{section}
\numberwithin{table}{section}

\newcommand{\Sig}{\boldsymbol{\Sigma}}
\newcommand{\xvec}{\mathbf{x}}
\newcommand{\zvec}{\mathbf{z}}
\newcommand{\Ltwo}{L^2(\Omega, d\zvec)}
\DeclareMathOperator{\cond}{cond}

\theoremstyle{plain}
\newtheorem{proposition}{Proposition}[section]
\theoremstyle{definition}
\newtheorem{remark}[proposition]{Remark}

\providecommand{\doi}[1]{\href{https://doi.org/#1}{doi:#1}}
\begin{document}
\thispagestyle{firstpage}

\begin{center}
{\LARGE\bfseries Geometry-Adapted Spectral Pricing of\\[3pt]
Two-Asset Knockout Options\par}
\vspace{16pt}
{\large Alvin Yadav\textsuperscript{1,2,$\ast$} \qquad S\"oren Petrat\textsuperscript{1}\par}
\vspace{10pt}
{\small \textsuperscript{1}School of Science, Constructor University, Germany\par}
\vspace{2pt}
{\small \textsuperscript{2}TUM School of Natural Sciences, Department of Physics,
Technical University of Munich, Germany\par}
\vspace{6pt}
{\small \textsuperscript{$\ast$}Corresponding author:
\href{mailto:alvin.yadav@tum.de}{\texttt{alvin.yadav@tum.de}},
\href{mailto:yadavalvin77@gmail.com}{\texttt{yadavalvin77@gmail.com}}\par}
\vspace{2pt}
{\small S\"oren Petrat:
\href{mailto:spetrat@constructor.university}{\texttt{spetrat@constructor.university}}\par}
\vspace{8pt}
{\small \today\par}
\end{center}

\vspace{4pt}
\noindent\rule{\textwidth}{0.4pt}
\begin{abstract}
\noindent
In this paper we discuss the pricing of two-asset European knockout options with
eigenfunction expansions adapted to the boundaries within the Black--Scholes framework.
The standard change of variables turns the Black--Scholes equation into the heat equation
on a bounded domain, and the shape of the transformed barrier selects the eigenbasis.
Here, we consider Fourier sine modes for rectangles, Bessel modes for discs, and Mathieu
modes for ellipses. Since the eigenfunctions are chosen to be automatically adapted to
the boundary, once we have decomposed the payoff with respect to the eigenbasis, we
immediately obtain an approximation of the option price as a finite sum, which holds
for every maturity above a chosen minimum at once and gives the spot Greeks without further solves. A stable implementation of the method accompanies the paper. Our main
contribution is a reliable, geometry-adapted implementation for continuously monitored
two-asset barriers, with a careful account of the evaluation of Mathieu functions and of
repeated valuation. We pay particular attention to elliptical boundaries, which require Mathieu functions
computed from their three-term recurrence and a payoff projection weighted by the
Jacobian of elliptic coordinates. We compare the eigenfunction approach in detail with
a second-order finite-difference scheme in whitened coordinates and with the Monte Carlo
method. On the curved barriers the prices agree with the finite differences to within
$0.002\%$. At matched accuracy neither method is uniformly faster, so the case for the
spectral method rests on its exact dependence on time, on cheap revaluation for new
payoffs on a fixed barrier, and on its use as an independent check.


\end{abstract}
\vspace{-6pt}
\noindent\rule{\textwidth}{0.4pt}

\section{Introduction}
\label{sec:intro}

A knockout option is cancelled if the underlying leaves a prescribed region before
maturity. For a single asset the region is an interval, and closed-form prices for
single barrier options have been available for decades
\citep{merton1973, reiner1991, rich1994}, with double
barriers following soon after \citep{kunitomo1992, geman1996, pelsser2000}. Contracts
on two assets are common in foreign exchange and structured products: a double
no-touch on two currency pairs, a worst-of call that is cancelled when either
underlying falls below a level, or a basket call that is cancelled when the joint move
of the two assets becomes too large. For these contracts the survival region is a
two-dimensional set whose boundary is a curve fixed by the term sheet, and closed forms
or series solutions exist only in special cases, such as one-sided barriers on each
asset, which a decorrelating change of variables maps to a wedge
\citep{he1998, zhou2001, escobar2014}.

For the pricing of such options, three families of numerical methods are in common use.
Monte Carlo simulation
\citep{glasserman2004} accepts any boundary shape, but the discretely monitored
estimator carries a bias of order $\sqrt{\Delta t}$ that has to be removed by a
Brownian-bridge correction \citep{broadie1997, gobet2000, gobet2009}, and its
statistical error decreases only as the inverse square root of the number of paths.
Finite-difference schemes are efficient in two dimensions but step through time, and
a curved boundary that does not align with the grid needs a special stencil such as
that of \citet{shortley1938}, or an immersed-interface treatment as in
\citet{leveque1994}. Spectral methods
converge at a rate limited only by the smoothness of the solution
\citep{boyd2001, trefethen2000}, provided that the basis matches the domain.

The Greeks matter in practice as much as the price, because hedging and risk reporting
depend on them and they are recomputed whenever the market moves. Obtained by
bump-and-revalue, each sensitivity costs further solutions and adds the error of the bump
to that of the solver; the seven spot quantities and three market sensitivities of a
two-asset contract then take about sixteen solutions. Cheaper routes exist: one
finite-difference solution gives the spot Greeks at every grid node, and simulation
admits pathwise, likelihood-ratio and smoothed estimators \citep[Ch.~7]{glasserman2004}.

This paper develops a spectral pricer in which the basis is chosen after the geometry
has been fixed. Changes of variable reduce the two-asset Black--Scholes equation to a
heat equation on a bounded domain with a homogeneous Dirichlet condition, and each of
the barrier types above maps onto a domain where the Laplacian separates: a rectangle
(Fourier sine modes), a disc (Bessel modes) or an ellipse (Mathieu modes). Each mode
evolves in time by an exact exponential factor, so the price at any spot and time is a
finite modal sum, and the spot Greeks follow by differentiating that sum. The work belongs to the
tradition of spectral and eigenfunction expansions in option pricing
\citep{lewis1998, lewis2000, davydov2003, linetsky2002exotic, linetsky2004spectral,
linetsky2004asian, linetsky2007spectral, lipton2001, lipton2021transforms}, most of which
treats one-dimensional problems; in two dimensions, Fourier-cosine expansions have been
developed for options on two assets \citep{ruijter2012}. The ingredients used here for
curved barriers, separation of the Laplacian on the disc and the ellipse, the Mathieu
recurrence and its Bessel-product series, are classical
\citep{mclachlan1947, troesch1973, wilson2007, nist2010}; the contribution is their
implementation for pricing and hedging two-asset knockout options on three geometries.

The ellipse arises from a Euclidean disc in log-return space, a stylised barrier on the
size of the joint move that we use as a test case. Separation of variables on the
ellipse leads to the Mathieu equation
\citep{mclachlan1947, morse1953, abramowitz1964, nist2010}, and two numerical choices
decide the accuracy of this case: how the Mathieu functions are computed, and in which
measure the payoff is projected onto them (Section~\ref{sec:bases}).

Our main contributions are the following:

\begin{enumerate}\setlength\itemsep{3pt}
\item A single spectral pipeline for three barrier geometries, applied to six
contracts: a double no-touch, a worst-of down-and-out call and a spread call on
rectangles, a basket call with a Mahalanobis barrier (a disc after transformation),
and two basket calls with Euclidean barriers of radius $0.5$ and $0.3$ (ellipses after
transformation). Correlated assets on a rectangle are handled by a Galerkin
diagonalisation of the generator in log-return coordinates, where the rectangle keeps
its shape.

\item Spot Greeks from the modal sum (analytic deltas and theta, with gammas from
differences of the analytic gradient), compared on all six contracts with
finite-difference Greeks read from one solve and with Monte Carlo deltas. On the curved
barriers they agree with the finite-difference references to within $0.06\%$; on the
rectangles the Fourier gammas converge slowly in the number of modes and differ by up to
$8.3\%$.

\item For the elliptic geometry, a construction of both Mathieu families from their
three-term recurrence, posed as a symmetric tridiagonal eigenproblem, and a projection
of the payoff in the Lebesgue measure of the whitened coordinates, which in elliptic
coordinates carries the
Jacobian $J = c^2(\sinh^2\mu + \sin^2\nu)$. With both, the elliptic prices agree with
extrapolated finite differences to within $0.002\%$.

\item A proof that the Mathieu and Bessel expansions are pointwise solutions of the
pricing equation, whereas the Fourier expansion with correlated assets is only a
Galerkin solution, together with a numerical control that separates the two cases. The
residual of the pricing equation evaluated from the computed price and Greeks
(Section~\ref{sec:residual}) therefore checks the eigenfunctions and the Greeks of the
curvilinear bases, though not their coefficients, and is not a reliable test of the
rectangular basis, even though all three bases price correctly.

\item A validation protocol that combines comparison with two independent methods, a
second-order finite-difference scheme in whitened coordinates and bridge-corrected Monte
Carlo, with sealed holdout configurations, which are written down before any tuning and
evaluated once (Section~\ref{sec:holdouts}), and a comparison of cost at matched
accuracy (Section~\ref{sec:cost}).
\end{enumerate}

The method is restricted to two assets, European exercise, continuous monitoring and
constant coefficients, and it is not a general replacement for finite differences: at
matched accuracy neither is uniformly faster (Section~\ref{sec:cost}). Its strengths are
an exact dependence on time, which gives every maturity from one projection, cheap
revaluation for a new payoff on a fixed barrier, and an expansion whose errors arise
differently from those of a grid, which makes it an independent check.

The rest of the paper is organised as follows. Section~\ref{sec:problem} states the
problem, the six contracts and the reduction to the heat equation.
Section~\ref{sec:bases} constructs the three eigenbases and the payoff projection, and
proves the distinction between pointwise and Galerkin solutions.
Section~\ref{sec:greeks} derives the price and the Greeks from the modal sum and
defines the cost regimes. Section~\ref{sec:validation} describes the benchmarks and
the validation protocol, and Section~\ref{sec:results} reports prices, Greeks, cost,
the residual tests, the sealed holdouts and the refinement of the numerical settings.
Section~\ref{sec:discussion} discusses the
scope of the results and the outlook, and Section~\ref{sec:conclusion} provides a
concluding summary.

\section{Problem formulation}
\label{sec:problem}

\subsection{The two-asset knockout problem}

Let $S_1(t)$ and $S_2(t)$ follow correlated geometric Brownian motions under the
risk-neutral measure \citep{black1973, merton1973},
\begin{equation}
\frac{dS_i}{S_i} = r\, dt + \sigma_i\, dW_i,
\qquad d\langle W_1, W_2\rangle = \rho\, dt,
\qquad i = 1, 2,
\label{eq:gbm}
\end{equation}
where $r$ is the risk-free rate, $\sigma_i > 0$ is the volatility of asset $i$ and
$\rho \in (-1, 1)$ is the instantaneous correlation. The state is described by the
log-returns $x_i = \ln(S_i / S_i^0)$ relative to reference prices $S_i^0$ fixed by the
contract, collected in $\xvec = (x_1, x_2)^\top$. In our test configurations the
reference prices equal the spot prices at the valuation date, but the two roles are
distinct: the barrier and the payoff are defined through $S_i^0$, so a change of spot
moves the state $\xvec$ and leaves the contract unchanged. A knockout contract pays
$g(S_1(T), S_2(T))$ at maturity $T$ if $\xvec$ stays inside an open survival region
$\Omega_x \subset \mathbb{R}^2$ for the whole life of the contract, and nothing
otherwise; it is knocked out at the first contact with $\partial\Omega_x$. Its value
$V(\xvec, t)$ satisfies the two-asset Black--Scholes equation
\citep[see, e.g.,][]{kwok2008}
\begin{equation}
\partial_t V + \tfrac{1}{2}\sum_{i,j=1}^{2} \Sigma_{ij}\, \partial_{x_i}\partial_{x_j} V
+ \sum_{i=1}^{2}\left(r - \tfrac{1}{2}\sigma_i^2\right) \partial_{x_i} V - rV = 0,
\qquad \xvec \in \Omega_x,
\label{eq:pde-x}
\end{equation}
where
\begin{equation}
\Sig =
\begin{pmatrix}
\sigma_1^2 & \rho\,\sigma_1\sigma_2 \\
\rho\,\sigma_1\sigma_2 & \sigma_2^2
\end{pmatrix}
\label{eq:sigma}
\end{equation}
is the covariance matrix of the log-returns per year, with the terminal condition
$V(\xvec, T) = g(\xvec)$, where $g(\xvec) = g(S_1^0 e^{x_1}, S_2^0 e^{x_2})$ denotes the
payoff written in log-returns, and the boundary condition $V = 0$ on $\partial\Omega_x$
for $t < T$.

\subsection{The six contracts}
\label{sec:contracts}

Three barrier shapes cover the contracts studied here. A \emph{rectangle}
$\ell_i \le x_i \le \ell_i + W_i$, with lower edges $\ell_i$ and widths $W_i$,
corresponds to separate barriers on each asset, as in a double no-touch. A
\emph{Mahalanobis ellipse} $\xvec^\top\Sig^{-1}\xvec \le R^2$ measures the joint move in
units of the assets' own volatility and correlation; its radius $R$ counts one-year
standard deviations, and $\Sig$ is the covariance of the pricing model, so the barrier
is tied to the model (Section~\ref{sec:greek-defs}). A \emph{Euclidean disc}
$x_1^2 + x_2^2 \le R^2$ limits the raw joint move and treats the two log-returns
symmetrically; its radius is a log-return, so the two radii are not directly
comparable.

The payoffs are instances of four standard forms, each paid at maturity $T$ only if the
barrier has not been touched. A \emph{double no-touch} pays a fixed amount if each asset
stays inside its corridor $L_i \le S_i \le U_i$; in log-returns the corridor is the
rectangle with $\ell_i = \ln(L_i/S_i^0)$ and $W_i = \ln(U_i/L_i)$. A \emph{worst-of call}
pays $(S^0 m - K)^+$ on the worst performance $m = \min(S_1/S_1^0,\, S_2/S_2^0)$
\citep{stulz1982}, where $K$ is the strike and $S^0 = S_1^0 = S_2^0$ the common initial
price, and it is knocked out when $m$ falls below a barrier level $B$, which is a level
of performance rather than of price. A \emph{spread call} pays $(S_1 - S_2 - K)^+$; for
$K = 0$ it is the exchange option of \citet{margrabe1978}, and for $K \neq 0$ it has no
elementary closed form, although approximations such as that of \citet{kirk1995} and
exact integral representations exist. A \emph{basket call} with weights $w_1, w_2$ pays
$(w_1 S_1 + w_2 S_2 - K)^+$.

These payoffs are of two kinds. The basket, spread and worst-of calls are continuous
with a kink along the strike line, and none of them vanishes everywhere on the
barrier. The double no-touch pays a constant inside the rectangle, so its entire
structure is the jump to zero at the boundary. Both kinds are handled by the same
pipeline without modification. The spread call carries no barrier and is included as a
test of the Fourier--Galerkin basis with strong correlation on a large rectangle. Table~\ref{tab:contracts} lists the six contracts with our test
configuration, which is used throughout the paper.

\begin{table}[H]
\centering
\caption{The six contracts. All have $S_1^0 = S_2^0 = 100$, $r = 0.05$ and $T = 1$, and
$m = \min(S_1/S_1^0,\, S_2/S_2^0)$ denotes the worst performance. The spread call has no
barrier and is priced on the truncated domain $|x_i| \le 1.5$, whose edges lie $4.3$ and
$6$ standard deviations from the spot; the worst-of region is truncated above at
$x_i \le \ln 0.6 + 1.5 \approx 0.989$, that is $S_i \le 269$. All three methods of Section~\ref{sec:validation} price the
same truncated contracts. Basis and Modes are the eigenfunction family of
Section~\ref{sec:bases} and the number of retained modes. The configuration files in the accompanying repository are, in
row order, \texttt{dnt}, \texttt{worst\_of}, \texttt{spread}, \texttt{mahalanobis},
\texttt{default} and \texttt{tight\_barrier}.}
\label{tab:contracts}
\footnotesize
\setlength{\tabcolsep}{3.8pt}
\begin{tabular}{@{}lllrrrlr@{}}
\toprule
\textbf{Contract} & \textbf{Payoff $g$} & \textbf{Survival region}
  & $\sigma_1$ & $\sigma_2$ & $\rho$ & \textbf{Basis} & \textbf{Modes} \\
\midrule
Double no-touch    & $1$                   & $(S_1, S_2) \in [80, 125] \times [75, 130]$ & $0.20$ & $0.25$ & $0.40$ & Fourier & $400$ \\
Worst-of call      & $(100\, m - 90)^+$    & $m \ge 0.6$                                  & $0.25$ & $0.30$ & $0.50$ & Fourier & $1024$ \\
Spread call        & $(S_1 - S_2 - 10)^+$  & none (truncated at $|x_i| \le 1.5$)          & $0.25$ & $0.35$ & $0.60$ & Fourier & $2500$ \\
Mahalanobis basket & $(S_1 + S_2 - 180)^+$ & $\xvec^\top\Sig^{-1}\xvec \le 1.5^2$         & $0.20$ & $0.30$ & $0.50$ & Bessel  & $55$ \\
Euclidean basket   & $(S_1 + S_2 - 180)^+$ & $x_1^2 + x_2^2 \le 0.5^2$                    & $0.20$ & $0.30$ & $0.50$ & Mathieu & $122$ \\
Euclidean, tight   & $(S_1 + S_2 - 180)^+$ & $x_1^2 + x_2^2 \le 0.3^2$                    & $0.20$ & $0.30$ & $0.50$ & Mathieu & $43$ \\
\bottomrule
\end{tabular}
\end{table}

\subsection{Reduction to the heat equation}
\label{sec:chain}

The reduction of the Black--Scholes equation \eqref{eq:pde-x} to the heat equation is
standard \citep{wilmott1995, kwok2008}, and for two correlated assets a linear change of
variables also removes the correlation \citep{he1998, zhou2001}. It is briefly recalled
here to fix the notation used throughout. Three changes of variable are involved. First,
the time to maturity $\tau = T - t$ turns the terminal condition into an initial
condition; from here on $V(\xvec, \tau)$ denotes the value at time to maturity $\tau$,
that is $V(\xvec, T - \tau)$ in the notation of \eqref{eq:pde-x}. Next, the exponential
transformation
\begin{equation}
V(\xvec, \tau) = e^{\boldsymbol{\beta}\cdot\xvec + \gamma\tau}\, u(\xvec, \tau),
\qquad
\boldsymbol{\beta} = -\Sig^{-1}\mathbf{b},
\qquad
\gamma = -r - \tfrac{1}{2}\boldsymbol{\beta}^\top \Sig\, \boldsymbol{\beta},
\label{eq:gauge}
\end{equation}
with the drift vector
$\mathbf{b} = (r - \tfrac{1}{2}\sigma_1^2,\ r - \tfrac{1}{2}\sigma_2^2)^\top$,
removes the first-order and zeroth-order terms. The function $u$ then solves
\begin{equation}
\partial_\tau u = \mathcal{L} u,
\quad
\mathcal{L} = a_{11}\,\partial^2_{x_1} + a_{12}\,\partial_{x_1}\partial_{x_2} + a_{22}\,\partial^2_{x_2},
\quad
a_{11} = \tfrac{1}{2}\sigma_1^2,\ \ a_{12} = \rho\,\sigma_1\sigma_2,\ \
a_{22} = \tfrac{1}{2}\sigma_2^2,
\label{eq:gauged}
\end{equation}
with $u = 0$ on $\partial\Omega_x$ and the initial condition
$u(\xvec, 0) = \tilde g(\xvec) = e^{-\boldsymbol{\beta}\cdot\xvec} g(\xvec)$. Because
$\boldsymbol{\beta}$ and $\gamma$ are constants, the exponential factor does not move
the boundary, and the Dirichlet condition is preserved. Finally, with the spectral
decomposition $\Sig = P D P^\top$, where $P$ is orthogonal and
$D = \mathrm{diag}(d_1, d_2)$ with $d_1, d_2 > 0$ because $\Sig$ is positive definite,
the whitening map
\begin{equation}
\zvec = D^{-1/2} P^\top \xvec
\label{eq:whitening}
\end{equation}
sends the anisotropic operator $\mathcal{L}$ to half the Laplacian, and the problem
becomes
\begin{equation}
\partial_\tau u = \tfrac{1}{2}\Delta u \ \text{ in } \Omega,
\qquad u\big|_{\partial\Omega} = 0,
\qquad u(\zvec, 0) = \tilde g(\zvec),
\label{eq:heat}
\end{equation}
where $\Omega$ is the image of $\Omega_x$ under \eqref{eq:whitening}.

\subsection{Barrier geometry after whitening}
\label{sec:geometry}

\begin{figure}[H]
\centering
\includegraphics[width=\textwidth]{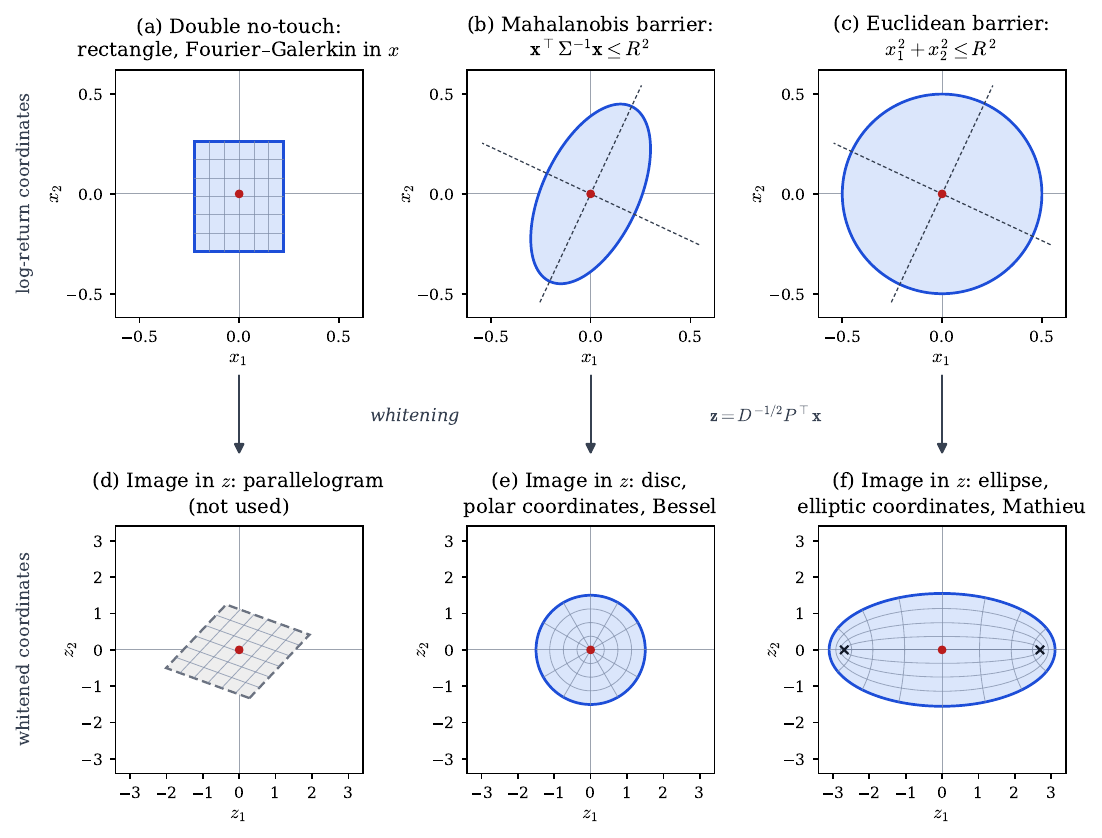}
\caption{The three survival regions in log-return coordinates (top) and their images
under the whitening map $\zvec = D^{-1/2}P^\top\xvec$ (bottom), each drawn for the
market of its contract in Table~\ref{tab:contracts}. (a, d)~The double-no-touch rectangle becomes a
parallelogram, so the sine basis is applied in $\xvec$ (shaded) rather than in
$\zvec$. (b, e)~The Mahalanobis ellipse becomes a disc, with the polar grid on which
the Bessel modes separate. (c, f)~The Euclidean disc becomes an ellipse, with the
confocal elliptic grid and the foci ($\times$) on which the Mathieu modes separate.
Dashed lines in (b) and (c) are the principal axes of $\Sig$.}
\label{fig:geometry}
\end{figure}

The map \eqref{eq:whitening} is linear, so it sends conics to conics, but it does not
preserve their shape. Figure~\ref{fig:geometry} shows the three survival regions before
and after the map, each for the market of the contract it illustrates. The Euclidean
disc $|\xvec| \le R$ becomes an ellipse with semi-axes $R/\sqrt{d_1}$ and
$R/\sqrt{d_2}$, whose eccentricity grows with the disparity of the volatilities and
with $|\rho|$; the Laplacian separates in elliptic coordinates, which leads to Mathieu
functions. The Mahalanobis ellipse becomes a disc of radius $R$, because
$\xvec^\top\Sig^{-1}\xvec = |\zvec|^2$; the Laplacian separates in polar coordinates,
which leads to Bessel functions. The rectangle becomes a parallelogram whenever
$\rho \neq 0$ (panel d), and the Laplacian does not separate on a parallelogram. The
rectangle is therefore kept in the log-return coordinates, where it is a coordinate
rectangle and products of sines satisfy the Dirichlet condition. The cost of that
choice is that the operator \eqref{eq:gauged} keeps its cross-derivative term
$a_{12}\,\partial_{x_1}\partial_{x_2}$, which Section~\ref{sec:fourier} treats by Galerkin
diagonalisation. Once $\Omega_x$ and $\Sig$ are given, the basis is therefore fixed.

More general elliptical barriers $\xvec^\top A\,\xvec \le R^2$, with $A$ symmetric and
positive definite, are covered by the same construction. The map \eqref{eq:whitening}
sends such a barrier to the ellipse $\zvec^\top B\,\zvec \le R^2$ with
$B = D^{1/2}P^\top A\,P D^{1/2}$, on which the Mathieu modes apply once the elliptic
coordinates are aligned with the principal axes of $B$; the Laplacian is invariant
under that rotation. The Euclidean disc ($A = I$) and the Mahalanobis ellipse
($A = \Sig^{-1}$, $B = I$) are the two special cases treated here. A general ellipse is
specified by two semi-axes and an orientation rather than by a single radius, and this
more flexible barrier family is not implemented in this paper.

\subsection{Modal solution}
\label{sec:modal}

Let $\{\Psi_n\}$ be the Dirichlet eigenfunctions of the Laplacian on $\Omega$,
\begin{equation}
-\Delta \Psi_n = \lambda_n^2\, \Psi_n \ \text{ in } \Omega,
\qquad \Psi_n\big|_{\partial\Omega} = 0 ,
\label{eq:helmholtz}
\end{equation}
ordered so that $0 < \lambda_1 \le \lambda_2 \le \cdots$. We write the eigenvalues as
$\lambda_n^2$, so that $\lambda_n$ is the wavenumber of the mode; this keeps the decay
rate $\tfrac{1}{2}\lambda_n^2$ below and the Mathieu parameter \eqref{eq:q} simple. The
eigenfunctions form a complete orthogonal system in $\Ltwo$ \citep{courant1953}, and
each evolves independently under
\eqref{eq:heat}, so that
\begin{equation}
u(\zvec, \tau) = \sum_n c_n\, \Psi_n(\zvec)\, e^{-\frac{1}{2}\lambda_n^2 \tau},
\qquad
c_n = \frac{\langle \tilde g,\, \Psi_n\rangle}{\langle \Psi_n,\, \Psi_n\rangle},
\qquad
\langle f, h \rangle = \int_\Omega f\, h \, d\zvec .
\label{eq:modal}
\end{equation}
The series converges in $\Ltwo$ and attains the payoff as its initial value in that
sense. For a payoff that does not vanish on $\partial\Omega$, such as the double
no-touch, the payoff and the boundary condition are incompatible where they meet at
$\tau = 0$, and the solution is classical only for $\tau > 0$. In computation the sum is
restricted to a finite set $\mathcal{N}$ of retained modes,
\begin{equation}
u_N(\zvec, \tau) = \sum_{n \in \mathcal{N}} c_n\, \Psi_n(\zvec)\, e^{-\frac{1}{2}\lambda_n^2 \tau},
\label{eq:modal-N}
\end{equation}
which satisfies the heat equation and the boundary condition but starts from the
orthogonal projection $\mathcal{P}_N \tilde g$ of the payoff onto the retained modes rather than
from $\tilde g$ itself; the price computed from it is denoted $V_N$.

Two properties of \eqref{eq:modal-N} drive the rest of the paper. First, the time
dependence is exact: there is no time discretisation and therefore no time-stepping
error. Second, the eigenvalues and eigenfunctions depend on $\Omega$ and $\Sig$ but not
on the payoff, the spot or the maturity. A new spot or a new time to maturity requires
only a new evaluation of \eqref{eq:modal-N}, provided the retained modes suffice at that
maturity (Section~\ref{sec:refinement}), and a new payoff on the same barrier and
market requires only new coefficients $c_n$. On the rectangle the same form holds in
the coordinates $\xvec$, with the modes of Section~\ref{sec:fourier}.

If $\mathcal{N}$ contains every mode with $\lambda_n^2 < \Lambda$, then for
$\tau \ge 1/\Lambda$ the truncation error satisfies
\begin{equation}
|u(\zvec, \tau) - u_N(\zvec, \tau)| \le \sqrt{\frac{e\Lambda}{4\pi}}\;
e^{-\frac{1}{2}\Lambda\tau}\, \big\|(I - \mathcal{P}_N)\tilde g\big\|,
\qquad
\big\|(I - \mathcal{P}_N)\tilde g\big\|^2 = \|\tilde g\|^2
  - \sum_{n \in \mathcal{N}} c_n^2 \|\Psi_n\|^2 ,
\label{eq:trunc-bound}
\end{equation}
with norms in $\Ltwo$, which follows from the spectral gap and the domination of the
killed heat kernel by the free one; the price error is at most
$e^{\boldsymbol{\beta}\cdot\xvec + \gamma\tau}$ times the right-hand side.

\section{Eigenbases for the three geometries}
\label{sec:bases}

\subsection{Rectangle: Fourier--Galerkin modes}
\label{sec:fourier}

On the rectangle $\Omega_x = (\ell_1, \ell_1 + W_1) \times (\ell_2, \ell_2 + W_2)$ the
basis is built from the sine products
\begin{equation}
\varphi_{nk}(\xvec) = \sin(n\pi\xi_1)\,\sin(k\pi\xi_2),
\qquad \xi_i = \frac{x_i - \ell_i}{W_i},
\qquad n, k = 1, \ldots, N,
\label{eq:sines}
\end{equation}
which vanish on the boundary and are orthogonal in $L^2(\Omega_x, d\xvec)$. The
operators $\partial^2_{x_1}$ and $\partial^2_{x_2}$ map each $\varphi_{nk}$ to a
multiple of itself, but the cross derivative maps it to a product of cosines, which
couples $\varphi_{nk}$ to every $\varphi_{n'k'}$ with $n + n'$ and $k + k'$ both odd.
The modes used for pricing are therefore computed by the Galerkin method
\citep{boyd2001}, which makes the residual of the eigenvalue equation orthogonal to every
retained sine product: they are the eigenvectors of the $N^2 \times N^2$ Galerkin matrix
\begin{equation}
H_{(n,k),(n',k')} = -\big\langle \hat\varphi_{nk},\ \mathcal{L}\,\hat\varphi_{n'k'} \big\rangle,
\qquad \hat\varphi = \varphi / \|\varphi\|,
\label{eq:galerkin-matrix}
\end{equation}
in which $\mathcal{L}$ is the operator of \eqref{eq:gauged}. Each eigenpair
$(\Psi_i, \tfrac{1}{2}\lambda_i^2)$ of $H$ defines a mode $\Psi_i$, a combination of
sine products, that decays as $e^{-\lambda_i^2\tau/2}$, so the truncated modal form
\eqref{eq:modal-N} carries over, with the difference that the expansion now evolves
under the Galerkin approximation of $\mathcal{L}$ rather than under $\mathcal{L}$ itself.
For uncorrelated assets $H$ is diagonal and the modes are the sine products themselves,
with $\tfrac{1}{2}\lambda^2 = a_{11}(n\pi/W_1)^2 + a_{22}(k\pi/W_2)^2$. The coefficients
are inner products in $L^2(\Omega_x, d\xvec)$, evaluated by the trapezoidal rule on
$M = \max(120, 4N)$ equally spaced interior points per side, with spacing $W_i/(M+1)$;
the sine products vanish at the edges, so the end points contribute nothing. The number of modes $N^2$ is
the convergence parameter; the production values are $400$ for the double no-touch,
$1024$ for the worst-of call and $2500$ for the spread call.

\subsection{Disc: Bessel modes}
\label{sec:bessel}

On the disc of radius $R$ in polar coordinates $(r, \theta)$ the eigenfunctions are
\begin{equation}
\Psi_{n,m}(r, \theta) = J_n\!\left(\frac{j_{n,m}\, r}{R}\right)
\begin{Bmatrix} \cos n\theta \\ \sin n\theta \end{Bmatrix},
\qquad
\lambda_{n,m} = \frac{j_{n,m}}{R},
\label{eq:bessel}
\end{equation}
where $j_{n,m}$ is the $m$-th positive zero of the Bessel function $J_n$, and for $n = 0$
only the cosine occurs. The zeros are available from standard routines, and their cost
is negligible at the sizes used here. The production basis keeps every mode with
$\lambda^2 < \Lambda$, where $\Lambda = \lambda_1^2 + (2/\tau_{\min}) \ln(1/\varepsilon)$
with $\tau_{\min} = T/4$ and $\varepsilon = 10^{-6}$, so that at $\tau_{\min}$ the factor
$e^{-\frac12\lambda^2\tau}$ of the first omitted mode is at most $\varepsilon$ times that of
the lowest; on the disc of the Mahalanobis basket this gives $55$ modes, of orders
$n \le 11$.

\subsection{Ellipse: Mathieu modes}
\label{sec:mathieu}

The Dirichlet eigenfunctions of an ellipse are the modes of the vibrating elliptic
membrane, a classical problem \citep{troesch1973, wilson2007}, and \citet{gutierrez2003}
give an accessible introduction to the Mathieu functions it involves. Let $c$ be the
semi-focal distance of the transformed ellipse, so that $c^2$ is the difference of the
squares of its semi-axes. Elliptic coordinates $(\mu, \nu)$ are
defined by
\begin{equation}
z_1 = c \cosh\mu \cos\nu,
\qquad
z_2 = c \sinh\mu \sin\nu,
\qquad
\mu \ge 0, \quad \nu \in [0, 2\pi),
\label{eq:elliptic}
\end{equation}
so that curves of constant $\mu$ are confocal ellipses and curves of constant $\nu$ are
confocal hyperbolae (Figure~\ref{fig:elliptic-grid}). The barrier is the coordinate
curve $\mu = \mu_0$, where $\tanh\mu_0$ is the ratio of the minor to the major
semi-axis, and the Dirichlet condition becomes a condition at a fixed value of one
coordinate. Substituting $\Psi(\mu, \nu) = M(\mu)\, \Phi(\nu)$ into
\eqref{eq:helmholtz} gives the coupled pair
\begin{align}
\Phi'' + \left(a - 2q \cos 2\nu\right) \Phi &= 0,
&& \text{(angular Mathieu equation)} \label{eq:angular}\\[3pt]
M'' - \left(a - 2q \cosh 2\mu\right) M &= 0,
&& \text{(radial Mathieu equation)} \label{eq:radial}
\end{align}
which share the separation constant $a$ and the Mathieu parameter
\begin{equation}
q = \frac{c^2 \lambda^2}{4}.
\label{eq:q}
\end{equation}
For fixed $q$, the angular equation with $2\pi$-periodic boundary conditions is a
periodic Sturm--Liouville eigenvalue problem for $a$ \citep{zettl2005}. It has
$2\pi$-periodic solutions only for discrete sets of values, $a_n(q)$ for the even
angular Mathieu functions $\mathrm{ce}_n(\nu, q)$ and $b_n(q)$ for the odd ones
$\mathrm{se}_n(\nu, q)$, which are orthogonal on $[0, 2\pi)$ for each $q$, and the matching radial solutions regular on the focal
segment are $\mathrm{Ce}_n(\mu, q)$ and $\mathrm{Se}_n(\mu, q)$. The Dirichlet condition
then selects the eigenvalues through
\begin{equation}
\mathrm{Ce}_n(\mu_0, q) = 0
\qquad \text{or} \qquad
\mathrm{Se}_n(\mu_0, q) = 0 ,
\label{eq:root}
\end{equation}
and each root $q_{n,m}$ gives $\lambda_{n,m} = 2\sqrt{q_{n,m}}/c$. In
\eqref{eq:root}, $q$ is the unknown being solved for, not a fixed parameter.

We compute both Mathieu families from the same Fourier coefficients. Writing
$\mathrm{ce}_n(\nu, q) = \sum_{r} A_r \cos(r\nu)$ and matching harmonics in
\eqref{eq:angular} gives the three-term recurrence
\begin{equation}
q\, A_{r-2} + \left(r^2 - a\right) A_r + q\, A_{r+2} = 0,
\label{eq:recurrence}
\end{equation}
away from the first harmonics, whose starting relations are given in
Appendix~\ref{app:mathieu}; it couples coefficients of one parity only. After a
rescaling of the first coefficient in one of the four symmetry classes, each class is a
real symmetric tridiagonal eigenproblem
\begin{equation}
\mathbf{T}(q)\, \mathbf{a} = a_n(q)\, \mathbf{a},
\label{eq:tridiag}
\end{equation}
in which the eigenvector $\mathbf{a}$ holds the Fourier coefficients and the eigenvalue
is the characteristic value ($b_n(q)$ in the two odd classes). Two consequences follow.
The eigenvectors of a real symmetric matrix are orthogonal to working precision, so the
angular functions at a common $q$ are orthonormal by construction, in the normalisation
$\pi^{-1}\int_0^{2\pi} \mathrm{ce}_n \mathrm{ce}_m\, d\nu = \delta_{nm}$ and likewise for
$\mathrm{se}_n$ (the two-dimensional modes, each with its own $q$, are orthogonal
because the Dirichlet Laplacian is self-adjoint). And because $\mathbf{T}$ has strictly
positive off-diagonal entries for $q > 0$, the characteristic values within one class
are distinct, so the order $n$ of each computed function is fixed by its position in
the ordered spectrum. This removes the wrong-order selection described in
Remark~\ref{rem:library}; it does not keep physical eigenvalues apart, and close
eigenvalues occur legitimately, for example near the circular limit. The radial
functions are then assembled from the same coefficients as series of
Bessel-function products \citep[\S28.24]{nist2010}, for even order
\begin{equation}
\mathrm{Ce}_{2m}(\mu, q) \propto \sum_{k \ge 0} (-1)^k A_{2k}\, J_k(u_1)\, J_k(u_2),
\qquad
u_1 = \sqrt{q}\, e^{-\mu},
\quad
u_2 = \sqrt{q}\, e^{\mu},
\label{eq:radial-series}
\end{equation}
with a sum or difference of two such products in each of the other three classes
(Appendix~\ref{app:mathieu}). The constant factor is immaterial, because every mode is
normalised on the quadrature grid. The two families are consistent because they share
their coefficients.

At every $q$ the sign of each eigenvector is fixed so that
$\mathrm{ce}_n(0, q) > 0$ and $\mathrm{se}_n'(0, q) > 0$, which keeps the sign of
$\mathrm{Ce}_n(\mu_0, q)$ consistent from one value of $q$ to the next, so that a sign
change brackets a root and not a change of convention. The roots of \eqref{eq:root} are
bracketed by evaluating \eqref{eq:radial-series} at $\mu_0$ on a uniform grid of $15$
points per unit of $q$ on $[0.1, q_{\max}]$, $q_{\max} = c^2\Lambda/4$, and every sign
change is refined by Brent's method to $10^{-10}$ in $q$. A sign change is accepted only
where $a_n(q) < 2q\cosh 2\mu_0$, since otherwise the radial function cannot vanish at
$\mu_0$, and the $m$-th root of each family is checked to have $m - 1$ zeros in
$(0, \mu_0)$. Because $a_n(q) - 2q\cosh 2\mu_0$ decreases in $q$ and increases in $n$,
each order is scanned only above the value of $q$ where it changes sign, and the scan
stops at the first order for which it is positive at $q_{\max}$ in both families. The
truncation order of each class starts at $K = \max(2n + 16, 32)$ for order $n$ and is
doubled until the last coefficient is below $10^{-15}$ of its largest. A repeated root
would show as a near-duplicate in the Gram matrix of the modes on the quadrature grid,
where an overlap above $0.999$ removes the mode; this does not occur in the production
bases. The production basis keeps every mode with $\lambda^2 < \Lambda$, as on the
disc, which gives $122$ modes of orders $n \le 20$ on the Euclidean basket (scan to
$q_{\max} = 202.5$) and $43$ of orders $n \le 11$ on the tight basket.

The floor $q = 0.1$ of the scan limits the shapes that can be treated, and the limit is
sharp near the circle. The lowest root $q_1 = c^2\lambda_1^2/4$ belongs to the
fundamental mode, so every root lies above the floor exactly when $q_1$ does, and $q_1$
depends on the shape of the transformed ellipse alone, since $c$ scales with its size
and $\lambda_1$ inversely. Write $e^2 = 1 - \tanh^2\mu_0$ for its squared eccentricity;
$\tanh^2\mu_0$ is the ratio of the smaller to the larger eigenvalue of $\Sig$. As the
ellipse approaches a circle, $c \to 0$ and $q_1 \to 0$: in a sweep of $\sigma_2$ at
$\rho = 0$, $q_1$ falls from $0.28$ at $e^2 = 0.17$ to $0.11$ at $e^2 = 0.071$ and crosses
the floor near $e^2 = 0.067$. Below that the scan misses the fundamental mode. The
implementation detects this, because the first root it then finds in the order-zero
family has a zero inside $(0, \mu_0)$, and it refuses the shape rather than return a
price. As implemented, the method therefore treats covariance matrices whose eigenvalue
ratio is below about $0.93$; with equal volatilities this excludes $|\rho| < 0.035$. The
Euclidean contracts and holdouts of this paper have $e^2$ between $0.47$ and $0.75$. A
lower floor would extend the range but has not been validated, and the exact circle is
the Bessel case of Section~\ref{sec:bessel}.
The construction passes acceptance checks on the special
functions alone, with residuals of both Mathieu equations below $10^{-10}$,
orthonormality of the angular functions to $10^{-12}$ and a boundary residual at the
roots below $10^{-10}$ (Table~\ref{tab:certificates} in Appendix~\ref{app:mathieu}).

\begin{remark}[Library routines and the cosh series]
\label{rem:library}
Two simpler routes to the Mathieu functions are available, and neither is suitable for
the root scan \eqref{eq:root}. The first is a library implementation. The Mathieu
routines of SciPy \citep{virtanen2020}, which derive from the Fortran library of
\citet{zhang1996}, evaluate the angular and radial functions accurately wherever they
select the correct characteristic value: there, \texttt{mathieu\_modcem1} and
\texttt{mathieu\_modsem1} agree with the construction above to a relative error of
$10^{-10}$ for $q \ge 5$ and of $10^{-5}$ down to $q = 0.5$, at five values of $\mu$
between $0.1$ and $\mu_0$. In narrow intervals of $q$, however, the
characteristic value returned is that of a different order \citep{scipy4479}. For
$n \le 8$ and $q \le 350$ we find $18$ such intervals, in $11$ of the $17$ orders, in
each of the SciPy versions 1.15.3, 1.17.1 and 1.18.0; at $q = 35.5$, for example,
$a_8(q)$ is returned as $106.74$ instead of $77.34$. Inside such an interval every
function of that order is replaced by a function of another order, so a scan in $q$
registers a spurious sign change of $\mathrm{Ce}_n(\mu_0, q)$, and the spurious root
enters the basis as a near-duplicate of a genuine mode. The second route evaluates the
radial function from the angular coefficients as
$\mathrm{Ce}_n(\mu, q) = \mathrm{ce}_n(i\mu, q) = \sum_r A_r \cosh(r\mu)$
\citep{mclachlan1947}. This series is ill-conditioned for large $q$, because its terms
grow like $e^{r\mu}$ while the sum remains of order one. At the barrier of the Euclidean
basket the largest term exceeds the sum by up to $10^{12}$, and even with coefficients
exact to working precision the relative error of the sum reaches $3 \times 10^{-3}$ at
$q = 100$ and exceeds one from $q = 200$ on. The construction above avoids both
difficulties: the characteristic values are the ordered eigenvalues of a Jacobi matrix,
and the terms of the product series \eqref{eq:radial-series} are products of Bessel
functions whose arguments satisfy $u_1 u_2 = q$, so they do not grow like those of the
cosh series; over the parameter range of this paper the series meets the tolerances of
Table~\ref{tab:certificates}. The script \texttt{validation/paper1\_scipy\_mathieu.py} in the
accompanying repository reproduces these measurements.
\end{remark}

\begin{remark}[A Galerkin alternative]
\label{rem:galerkin-disc}
The Euclidean disc could also be treated without elliptic coordinates. In the
log-return coordinates $\xvec$ the barrier is a disc, on which the Bessel modes of
Section~\ref{sec:bessel} vanish, and the operator $\mathcal{L}$ of \eqref{eq:gauged}
could be diagonalised by the Galerkin method in that basis, as Section~\ref{sec:fourier}
does with sine products on the rectangle; an elliptical barrier can first be mapped to a
disc by a linear change of variables. The resulting modes approximate the Mathieu modes,
pulled back through \eqref{eq:whitening}, but they are eigenfunctions only of the
projected operator. The expansion would therefore in general be a Galerkin solution in
the sense of Section~\ref{sec:pointwise-galerkin} rather than a pointwise one. This is a
weaker property: the equation holds only against the retained test functions, the
eigenpairs carry an additional truncation error, and the pointwise residual is no longer
a valid check. \citet{wilson2007} compare the Mathieu and Galerkin approaches for the
elliptic membrane.
\end{remark}

\subsection{Projection of the payoff}
\label{sec:measure}

The coefficients in \eqref{eq:modal} are inner products in $\Ltwo$, and this measure is
fixed by the operator: the Laplacian is self-adjoint in $\Ltwo$, its eigenfunctions are
orthogonal there, and the heat semigroup is diagonal on them. In practice, the inner
products are evaluated by quadrature on a tensor grid in the natural coordinates of each
basis, and the area element of those coordinates has to be carried as a weight. For the
elliptic map \eqref{eq:elliptic},
\begin{equation}
d\zvec = J\, d\mu\, d\nu,
\qquad
J(\mu, \nu) = \left| \frac{\partial(z_1, z_2)}{\partial(\mu, \nu)} \right|
= c^2\left(\sinh^2\mu + \sin^2\nu\right),
\label{eq:jacobian}
\end{equation}
since the determinant of the map is
$c^2(\sinh^2\mu\,\cos^2\nu + \cosh^2\mu\,\sin^2\nu)$ and $\cosh^2\mu = 1 + \sinh^2\mu$.
The area element vanishes only at the two foci. In polar coordinates $J = r$, and on the rectangle
$J = 1$. On the elliptic grid, with Gauss--Legendre nodes $\mu_a$ and weights
$\omega_a$ on $(0, \mu_0)$, uniform nodes $\nu_b$ with spacing $\Delta\nu$, and
unit-normalised modes $\hat\Psi_n = \Psi_n / \|\Psi_n\|$ whose norms are computed on the
same grid, the coefficients are
\begin{equation}
\hat c_n = \sum_{a,b} \omega_a\, \Delta\nu\, J(\mu_a, \nu_b)\;
\tilde g(\mu_a, \nu_b)\, \hat\Psi_n(\mu_a, \nu_b),
\label{eq:galerkin}
\end{equation}
with no denominator, because $\langle \hat\Psi_n, \hat\Psi_n \rangle = 1$ on that grid.
The polar case is identical with $J = r$. The production grids have $50 \times 96$
nodes (ellipse) and $40 \times 96$ nodes (disc); doubling both dimensions of either grid
changes the curved-barrier prices by at most $0.002\%$.

\begin{figure}[H]
\centering
\includegraphics[width=\textwidth]{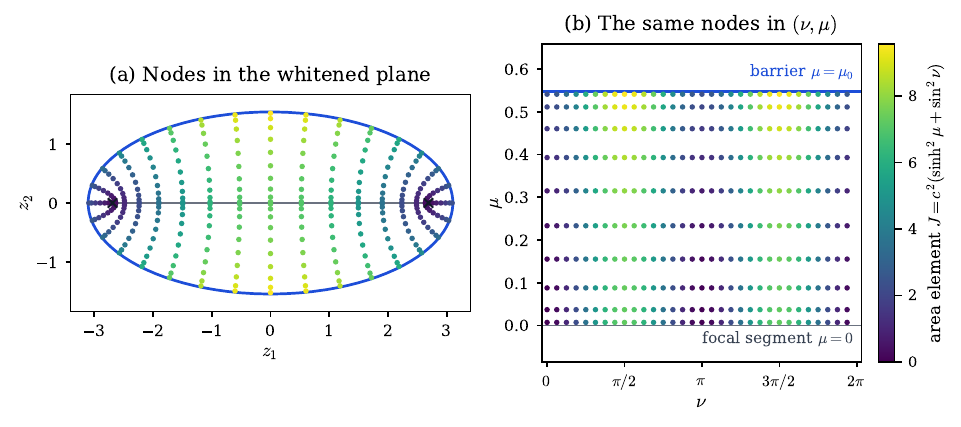}
\caption{Tensor quadrature grid for the Euclidean basket ($10 \times 32$ nodes shown;
the production grid has $50 \times 96$). (b)~The nodes are Gauss--Legendre in $\mu$ and
uniform in $\nu$. (a)~The same nodes in the whitened plane, coloured by the area element
$J = c^2(\sinh^2\mu + \sin^2\nu)$. The nodes crowd around the focal segment and near
the barrier and represent very different areas, so an unweighted sum over the nodes
weights the domain non-uniformly.}
\label{fig:elliptic-grid}
\end{figure}

The weight matters because a natural alternative is to fit the coefficients by
unweighted least squares over the grid nodes,
\begin{equation}
\min_{\{c_n\}} \ \sum_{a,b}
  \Big( \tilde g(\mu_a, \nu_b) - \sum_n c_n \hat\Psi_n(\mu_a, \nu_b) \Big)^{2}.
\label{eq:collocation}
\end{equation}
A node represents the area $\omega_a\,\Delta\nu\,J(\mu_a, \nu_b)$ of the whitened
plane, but \eqref{eq:collocation} counts every node once, so it approximately minimises
$\int_\Omega e^2 (\omega\,\Delta\nu\,J)^{-1} d\zvec$ rather than
$\int_\Omega e^2\, d\zvec$, where $e$ is the fitting error.
Figure~\ref{fig:elliptic-grid} shows the effect. The area represented by a node varies
strongly over the grid: $J$ vanishes at the two foci and grows like
$\tfrac{1}{4}c^2 e^{2\mu}$ towards the barrier, and the Gauss--Legendre nodes cluster at
both ends of $(0, \mu_0)$, so that the nodes crowd around the focal segment and again
near the barrier. The unweighted fit therefore minimises the error in a strongly
non-uniform measure, fixed jointly by the Jacobian and the density of the nodes, rather
than in $\Ltwo$. Weighting the rows of the least-squares problem by
$\sqrt{\omega_a \Delta\nu J}$, so that each squared residual carries the area weight
$\omega_a \Delta\nu J$, reproduces \eqref{eq:galerkin} to $10^{-12}$. Normalising the
modes fixes only the diagonal of the weighted Gram matrix; that its off-diagonal entries
vanish is a property of the quadrature, which we measure: the weighted Gram matrix of
the $122$ Mathieu modes is the identity to $9 \times 10^{-13}$ ($3 \times 10^{-14}$ for
the $55$ Bessel modes). Because of it, each coefficient is an independent inner
product, and adding modes on the same grid leaves the existing coefficients unchanged.
The price then changes only by the contributions of the added modes: the Mahalanobis
basket price at the spot, for example, is unchanged to fourteen significant figures
between $78$ and $136$ modes, and the two Euclidean baskets between the earlier index
truncations with five and six radial roots per order, because the added modes vanish at the centre of the domain
(Section~\ref{sec:prices}) or are damped by $e^{-\lambda_n^2 T/2}$.
Section~\ref{sec:holdouts} shows what the choice
of measure does to the elliptic prices.

A related question is the regularity of the payoff. The basket, spread and worst-of
payoffs have a kink along the strike line, and truncated expansions of non-smooth data
oscillate near the defect \citep{gottlieb1997, boyd2001}. A common remedy is to
pre-smooth the payoff by evolving it for a short time $\varepsilon$ with a
finite-difference solver before projecting it, and to evolve the expansion for the
remaining time $\tau - \varepsilon$; in our implementation the smoothing acts on the
transformed payoff $\tilde g$. Under the unweighted fit \eqref{eq:collocation} such smoothing can
appear beneficial, because it partly compensates for the wrong measure. With the
weighted projection it only adds its own bias: at a smoothing time of $0.5\%$ of $T$ it
moves the tight Euclidean basket by $-0.055\%$, which is outside its tolerance, and the
Mahalanobis basket by $+0.11\%$. On the rectangle, where $J = 1$, smoothing over $0.5\%$
of $T$ changes the spread call by less than $0.001\%$, and smoothing over $0.2\%$ of $T$
changes the worst-of call by $0.008\%$. Smoothing with the heat semigroup itself would
leave the spectral price unchanged in exact arithmetic, so these shifts measure mainly
the error of the finite-difference smoothing step. All results in this paper therefore
use the unsmoothed payoff.

\subsection{Pointwise and Galerkin solutions}
\label{sec:pointwise-galerkin}

The three bases solve the pricing equation in different senses, and the difference
decides which internal checks are meaningful. A truncated expansion is a pointwise solution
if it satisfies the equation at every point of the domain, which for the smooth expansions
considered here is a classical solution in the terminology of PDE theory. It is a
Galerkin solution if it satisfies the equation only after projection onto the retained
modes, that is, if $\langle \varphi, \partial_\tau u - \mathcal{L}u \rangle = 0$ for
every retained test function $\varphi$. This is the defining condition of the Galerkin
method \citep{boyd2001}, often called Galerkin orthogonality: the residual is orthogonal
to the retained modes but need not vanish. The Mathieu and Bessel modes are exact eigenfunctions of the
Laplacian, whereas the Fourier modes of Section~\ref{sec:fourier} are eigenfunctions only
of the projected operator.

\begin{proposition}[Pointwise solutions on the ellipse and the disc]
\label{prop:pointwise}
For $q > 0$ let $\Psi$ be either $\mathrm{Ce}_n(\mu, q)\,\mathrm{ce}_n(\nu, q)$ or
$\mathrm{Se}_n(\mu, q)\,\mathrm{se}_n(\nu, q)$, and let $\lambda^2 = 4q/c^2$. Then
$-\Delta\Psi = \lambda^2\Psi$ at every point of the ellipse; the same holds on the disc
for the functions \eqref{eq:bessel}. The Dirichlet condition on the barrier holds in
addition only when $q$ is a root of \eqref{eq:root}. Consequently every finite sum
$u_N(\zvec, \tau) = \sum_{n \in \mathcal{N}} c_n \Psi_n(\zvec) e^{-\lambda_n^2\tau/2}$ satisfies
$\partial_\tau u_N = \tfrac{1}{2}\Delta u_N$ pointwise in $\Omega$ for every $\tau > 0$
and for arbitrary coefficients $c_n$.
\end{proposition}

\begin{proof}
Away from the focal segment, $\Delta = J^{-1}(\partial_\mu^2 + \partial_\nu^2)$ with $J$
from \eqref{eq:jacobian} \citep{morse1953}. Writing $\Psi = M\Phi$, equations
\eqref{eq:angular} and \eqref{eq:radial} give
$(\partial_\mu^2 + \partial_\nu^2)(M\Phi) = M''\Phi + M\Phi''
= -2q(\cosh 2\mu - \cos 2\nu)\,M\Phi$, and
$\cosh 2\mu - \cos 2\nu = 2(\sinh^2\mu + \sin^2\nu) = 2J/c^2$. Hence
$\Delta\Psi = -(4q/c^2)\Psi = -\lambda^2\Psi$. These products are smooth across the
focal segment, where the coordinates are singular \citep{mclachlan1947}, so the identity
extends to the whole ellipse by continuity. The polar case is the classical separation
into Bessel's equation. Each term of $u_N$ then satisfies
$\partial_\tau(\Psi_n e^{-\lambda_n^2\tau/2}) = -\tfrac{1}{2}\lambda_n^2\Psi_n
e^{-\lambda_n^2\tau/2} = \tfrac{1}{2}\Delta(\Psi_n e^{-\lambda_n^2\tau/2})$, and the
equation is linear.
\end{proof}

\begin{proposition}[The Fourier--Galerkin modes are not pointwise solutions]
\label{prop:weak}
Let $\mathcal{S}_N$ be the span of the sine products \eqref{eq:sines}, $\mathcal{P}_N$ the
orthogonal projection onto $\mathcal{S}_N$ in $L^2(\Omega_x, d\xvec)$, and
$(\Psi, \tfrac{1}{2}\lambda^2)$ an eigenpair of \eqref{eq:galerkin-matrix}, so that
$\langle \varphi, \mathcal{L}\Psi + \tfrac{1}{2}\lambda^2\Psi \rangle = 0$ for every
$\varphi \in \mathcal{S}_N$. Then the pointwise residual
$\mathcal{R} = \mathcal{L}\Psi + \tfrac{1}{2}\lambda^2\Psi$ satisfies
\begin{equation}
\mathcal{R} = a_{12}\,(I - \mathcal{P}_N)\,\partial_{x_1}\partial_{x_2}\Psi .
\label{eq:weak-residual}
\end{equation}
If $a_{12} = 0$ then $\mathcal{R} \equiv 0$. If $a_{12} \neq 0$ then $\mathcal{R}$ is not
the zero function, for every $N$ and every eigenpair; it may still vanish at individual
points.
\end{proposition}

\begin{proof}
The Galerkin condition states that $\mathcal{P}_N\mathcal{R} = 0$, and
$(I - \mathcal{P}_N)\Psi = 0$ because $\Psi \in \mathcal{S}_N$, so
$\mathcal{R} = (I - \mathcal{P}_N)\mathcal{L}\Psi$. The terms $a_{11}\partial^2_{x_1}$
and $a_{22}\partial^2_{x_2}$ map $\mathcal{S}_N$ into itself and drop out, which gives
\eqref{eq:weak-residual}. For $a_{12} \neq 0$, differentiating \eqref{eq:sines} shows
that $\partial_{x_1}\partial_{x_2}\Psi$ is a nonzero finite combination of the products
$\cos(n\pi\xi_1)\cos(k\pi\xi_2)$ with $n, k \ge 1$. Such a combination is not in $\mathcal{S}_N$:
both it and every element of $\mathcal{S}_N$ are trigonometric polynomials in $(\xi_1, \xi_2)$,
so equality on the rectangle would extend to the whole plane, where the cosine sum is
even in $\xi_1$ and the sine sum is odd, forcing both to vanish. Hence
$(I - \mathcal{P}_N)\partial_{x_1}\partial_{x_2}\Psi \neq 0$.
\end{proof}

The Galerkin modes therefore satisfy the equation against every test function in
$\mathcal{S}_N$, while their pointwise residual carries the factor $a_{12}$ of the
correlation term. Proposition~\ref{prop:weak} does not say that the residual is
independent of $N$. As $N$ grows the Galerkin eigenpairs approach those of $\mathcal{L}$
on the rectangle, and the sampled residual of Section~\ref{sec:residual} decreases
slowly in our computations, though not necessarily monotonically; it is nonzero at every
finite $N$.

\begin{remark}[What the pointwise residual checks]
\label{cor:residual}
For the Mathieu and Bessel expansions the pointwise residual of the price vanishes up to
the accuracy with which the special functions and their derivatives are evaluated,
whatever the coefficients. At the points where it is evaluated, it therefore tests the
eigenfunctions and the computation of the Greeks, and it is blind to the projection. For
the Fourier--Galerkin expansion with $a_{12} \neq 0$ the residual is nonzero at any
truncation; it changes with the coefficients, but it is not by itself a measure of the
pricing error or a reliable test of the projection. Residual-based a posteriori estimates exist for Galerkin
approximations but are not used here; the pricing error is established by external
benchmarks.
\end{remark}

Section~\ref{sec:residual} turns these statements into a numerical test, and
Section~\ref{sec:residual-results} reports it.

\clearpage
\section{Prices, Greeks and cost}
\label{sec:greeks}

\subsection{Price}

Undoing the transformations of Section~\ref{sec:chain} for the truncated expansion
\eqref{eq:modal-N} gives the computed price $V_N$, an approximation of $V$, at any spot
and any time as a finite sum,
\begin{equation}
V_N(\xvec, \tau) = e^{\boldsymbol{\beta}\cdot\xvec + \gamma\tau}
  \sum_{n \in \mathcal{N}} c_n\, \Psi_n\!\left(D^{-1/2} P^\top \xvec\right)
  e^{-\frac{1}{2}\lambda_n^2\tau},
\label{eq:price}
\end{equation}
where $\mathcal{N}$ is the set of retained modes (Table~\ref{tab:contracts}) and on the
rectangle the modes are evaluated at $\xvec$ directly. Below, the Greeks are those of
$V_N$, and the index $N$ is dropped where no confusion arises. A valuation at a new
spot requires only the modes at the new point, and a valuation at a new time requires
only new exponential factors.

\begin{remark}[Survival and exit time]
\label{rem:survival}
With $g \equiv 1$ and coefficients $c^{1}_n$, $e^{r\tau}$ times the price \eqref{eq:price}
is the probability that the barrier is not reached within $\tau$,
$S(\xvec, \tau) = e^{\boldsymbol{\beta}\cdot\xvec}\sum_{n} c^{1}_n \Psi_n
e^{-\kappa_n\tau}$ with $\kappa_n = \tfrac12\lambda_n^2 + \tfrac12\boldsymbol{\beta}^\top
\Sig\boldsymbol{\beta}$. The exit-time density $-\partial_\tau S$ carries the further
factors $\kappa_n$, so the hazard rate $-\partial_\tau S / S$ tends to $\kappa_1$, and a
rebate of one paid at the hit before $T$ is worth
$1 - e^{-rT}S(\xvec, T) - r\, e^{\boldsymbol{\beta}\cdot\xvec}\sum_n c^{1}_n\Psi_n
(1 - e^{-\omega_n T})/\omega_n$, $\omega_n = \kappa_n + r$, one closed form per mode.
\end{remark}

\subsection{Greeks}
\label{sec:greek-defs}

The Greeks are the partial derivatives of the price. The spot Greeks are the deltas
$\Delta_i = \partial V/\partial S_i$, the gammas
$\Gamma_{ij} = \partial^2 V/\partial S_i \partial S_j$ and the theta
$\Theta = \partial V/\partial t$; they are derivatives with respect to the state and are
used for hedging \citep{hull2018}. The market Greeks are the vegas
$\mathcal{V}_i = \partial V/\partial \sigma_i$ and the rho $\varrho = \partial V/\partial r$,
which measure exposure to the model inputs.

Writing $V = G\,u$ with the exponential factor $G = e^{\boldsymbol{\beta}\cdot\xvec + \gamma\tau}$
and using $\partial/\partial S_i = S_i^{-1}\partial/\partial x_i$, the spot Greeks follow
from $u$ and its derivatives by the product rule,
\begin{align}
\Delta_i &= \frac{G}{S_i}\left(\beta_i u + \partial_{x_i} u\right),
\label{eq:delta}\\
\Gamma_{ii} &= \frac{G}{S_i^2}\left(\beta_i(\beta_i - 1)\,u + (2\beta_i - 1)\,\partial_{x_i}u
  + \partial^2_{x_i}u\right),
\label{eq:gamma}\\
\Gamma_{12} &= \frac{G}{S_1S_2}\left(\beta_1\beta_2\, u + \beta_2\,\partial_{x_1}u
  + \beta_1\,\partial_{x_2}u + \partial_{x_1}\partial_{x_2}u\right),
\label{eq:gamma12}\\
\Theta &= -G\left(\gamma u + \partial_\tau u\right),
\qquad
\partial_\tau u = -\tfrac{1}{2}\sum_n \lambda_n^2 c_n \Psi_n e^{-\frac{1}{2}\lambda_n^2\tau}.
\label{eq:theta}
\end{align}
The value of $u$, its gradient and $\partial_\tau u$ are evaluated analytically, so the
deltas and theta are analytic: the gradient differentiates the special functions and
passes through the chain rule of the elliptic or polar map and of the whitening matrix
$D^{-1/2}P^\top$, while on the rectangle the modes are functions of $\xvec$ already. The
polar chain rule contains factors $1/r$, and at the centre of the disc it is replaced by
its Cartesian limit; the elliptic chain rule divides by $c\sinh(\mu + i\nu)$, whose
squared modulus is $J$ and which vanishes only at the two foci, where no valuation point
lies in this paper. The gammas are not analytic in the same
sense: the second derivatives of $u$ are obtained by central differences of the
analytic gradient with a step $h = 10^{-4}$ in log-price, which requires the gradient at
four neighbouring points. The truncation error of this stencil is formally of order
$h^2 = 10^{-8}$ times fourth derivatives of $u$, which grow near the barrier and close
to maturity, and it sets the floor of the residual test of Section~\ref{sec:residual};
Section~\ref{sec:refinement} measures it.
Near the barrier the stencil may reach across it; it then differentiates the modal sum
continued beyond the barrier, which is smooth. No spot Greek requires a new solve.

The market Greeks are different in kind. A change in $\sigma_i$ changes $\Sig$, hence the
whitening map, the domain $\Omega$, the eigenvalues and the exponents
$\boldsymbol{\beta}$ and $\gamma$. A change in $r$ leaves $\Sig$, the domain and the
eigenpairs unchanged and enters only through $\boldsymbol{\beta}$ and $\gamma$, and hence
through the coefficients $c_n$. All three market Greeks are central differences, with
bumps of $0.01$ in volatility and $10^{-4}$ in the rate: the vegas over four re-solved
markets, and rho by projecting the payoff again on the fitted eigenbasis at the two
bumped rates, which gives the same value as re-solving at a fraction of the cost. A bump
of $0.01$ is not small against volatilities of $0.2$ to $0.35$; the finite-difference
benchmark uses the same bumps, and Section~\ref{sec:refinement} estimates the bias.

Every bump keeps the contract fixed: a spot bump moves the state $\xvec$ at fixed
reference prices $S_i^0$, barrier and payoff, and a volatility or rate bump changes the
market at fixed $S_i^0$, barrier and payoff, with one exception. The Mahalanobis barrier
$\xvec^\top\Sig^{-1}\xvec \le R^2$ is defined through the covariance of the pricing
model, and the spectral vegas of the Mahalanobis basket move it with the bumped $\Sig$;
they are sensitivities of a family of contracts whose barrier follows the volatilities,
not of a single contract. A vega at a fixed Mahalanobis barrier would turn the
transformed disc into an ellipse of the general kind described in
Section~\ref{sec:geometry}, which the spectral method does not implement here. The
finite-difference solver needs no such structure, and Section~\ref{sec:greek-results}
reports both kinds of vega from it.

\subsection{Cost regimes}
\label{sec:regimes}

The cost of a valuation depends on what has already been computed. The \emph{cold}
solve is the one-time work for a given market and barrier: the eigenvalues (the root scan
\eqref{eq:root}, the Bessel zeros, or the Galerkin matrix \eqref{eq:galerkin-matrix}),
the eigenfunctions, their norms and the projection. A \emph{warm} valuation, at a spot
not evaluated before, reuses all of these and evaluates every mode and its gradient at
the new point. A \emph{hot} valuation, at a spot already visited, for example at another
time to maturity, recomputes only the modal sum; for this the Mathieu implementation
caches the values and first two derivatives of its radial and angular functions at every
point visited. A new payoff on the same barrier and market needs only a new projection.

\section{Validation design}
\label{sec:validation}

The spectral prices and Greeks are compared with two independent methods whose errors
arise from unrelated mechanisms, and are subjected to two internal tests and to a
holdout protocol. This section describes each of them.

\subsection{Finite-difference benchmark}
\label{sec:fdm}

On the curved barriers the finite-difference benchmark solves the pricing equation in
whitened coordinates. For a matrix $W$ with $W\Sig W^\top = I$, the coordinates
$\zvec = W\xvec$ turn \eqref{eq:pde-x}, written in the time to maturity $\tau = T - t$,
into
\begin{equation}
\partial_\tau V = \tfrac{1}{2}\Delta_{\zvec} V + (W\mathbf{b})\cdot\nabla_{\zvec} V - rV,
\qquad \zvec \in W\Omega_x,
\label{eq:pde-z}
\end{equation}
with the drift vector $\mathbf{b}$ of \eqref{eq:gauge}, $V = 0$ on the barrier and
$V = g$ at $\tau = 0$. The equation has no mixed derivative. The solver takes $W = L^{-1}$
from the Cholesky factorisation $\Sig = LL^\top$ and works on the price itself, without
the exponential factor of \eqref{eq:gauge}, so it shares neither the whitening map
\eqref{eq:whitening} nor that factor with the spectral method. With the map
\eqref{eq:whitening} in place of the Cholesky factor, the extrapolated prices below
change by at most $1.3 \times 10^{-7}$ of the price.

The grid is uniform with spacing $h$ in both coordinates and covers the bounding box of
$W\Omega_x$; $h$ is the larger half-width of the box divided by $m$, and the spot
$\zvec = 0$ is a node. The second derivatives and the drift term use three-point
central differences. At nodes next to the barrier these are replaced by the
Shortley--Weller stencil \citep{shortley1938}, which places the boundary at its exact
intersection with the grid line rather than at the nearest node. Without a mixed
derivative, every term of the operator is treated in this way. The off-diagonal entries
of the resulting matrix $A_h$ are non-negative when $|(W\mathbf{b})_k|\,h \le 1$, which
holds on every grid used here, so $-A_h$ is a diagonally dominant M-matrix. With
$\mathbf{V}^n$ the vector of grid values at $\tau_n = n\,\Delta\tau$, time stepping uses
the Crank--Nicolson scheme \citep{crank1947},
\begin{equation}
\big(I - \tfrac{1}{2}\Delta\tau\,A_h\big)\,\mathbf{V}^{n+1}
= \big(I + \tfrac{1}{2}\Delta\tau\,A_h\big)\,\mathbf{V}^{n},
\label{eq:cn}
\end{equation}
which is second-order accurate in $\Delta\tau$ and A-stable but damps high-frequency
components only weakly. The first four steps are therefore replaced by eight
implicit-Euler half-steps,
$\big(I - \tfrac{1}{2}\Delta\tau\,A_h\big)\mathbf{V}^{k+1} = \mathbf{V}^{k}$, which damp
the payoff kink; for model problems this start restores second-order convergence in time
\citep{rannacher1984, giles2006}. Both kinds of step use the same matrix, which is
factorised once by a sparse LU decomposition.

Four grids are solved, $m = 40$, $80$, $160$ and $320$ with $125$, $250$, $500$ and
$1000$ steps. The three finest give the observed order of convergence $p$ and the
Richardson-extrapolated price \citep{richardson1911}
$V_R = V_{320} + (V_{320} - V_{160})/(2^p - 1)$. We call $e = |V_R - V_{320}|$ the
extrapolation step. It indicates the error of the reference but is not a standard error
or a bound: the order and the extrapolated value are fitted to the same data, and a small
step can also arise from cancellation. Three checks support the scheme. On a disc with a
closed-form solution, with and without drift, the error falls at order $2.00$. Refining
space and time separately on the Euclidean basket gives order $2.0$ in each, and with the
step counts above the time error is about fifty times smaller than the space error. On
the three curved contracts the observed order of the price is $1.97$ to $2.07$.

One solve gives the price at every node, and the spot Greeks follow from it without
further solves. At the spot, which is a node, the gradient and the Hessian in $\zvec$
come from central differences of the grid values; they are mapped back by
$\nabla_{\xvec} V = W^\top\nabla_{\zvec} V$ and
$\nabla^2_{\xvec} V = W^\top (\nabla^2_{\zvec} V)\, W$ and then to spot variables. Theta
is $-(A_h\mathbf{V})$ at the spot node and $\tau = T$, read from the semi-discrete
equation. At spots between nodes the same derivatives are taken from a local
$4 \times 4$ Lagrange interpolant of the grid values. Each Greek is extrapolated over
the grids in the same way as the price. The vegas and rho are central differences over
re-solved markets, with bumps of $0.01$ in volatility and $10^{-4}$ in the rate, on
$m = 80$, $160$ and $320$, extrapolated likewise.

On the rectangles the barrier is a coordinate rectangle in $\xvec$, and the benchmark
solves \eqref{eq:pde-x} directly on a uniform grid in $\xvec$ with $N$ points per side,
with the same time stepping and the same read-out of the Greeks. The mixed derivative
uses the four diagonal neighbours, which lie inside the region or on its edges, so no
special stencil is needed. Three grids, $N = 160$, $320$ and $640$ with $250$, $500$ and
$1000$ steps, give $V_R$ and $e$ as above, with $V_{640}$ in place of $V_{320}$. The
observed order of the price is $1.98$ and $2.09$ on the spread call and the double
no-touch. On the worst-of call it is only $0.76$, while its Greeks converge at orders
$1.6$ to $2.3$; we have not identified the cause, and its extrapolated price is less
reliable than the size of its step suggests. The vegas and rho on the rectangles come from markets re-solved on the same
three grids.

\begin{remark}[Finite differences in log-return coordinates on curved barriers]
\label{rem:xfd}
The $\xvec$-space solver can also be applied to the curved barriers, with the
Shortley--Weller stencil for the derivatives along each axis and the four-corner stencil
for the mixed derivative, whose corners outside the region are set to the boundary value
zero. Across a curved barrier this stencil differences the zero extension of the
solution, which is not smooth there, and the solver converges only at first order: the
observed order is $0.85$ to $1.08$ on the three curved contracts, and a solve at
$N = 320$ lies $0.05\%$ to $0.16\%$ from its extrapolated value. At $\rho = 0$, where the
mixed term vanishes, the same solver converges at order $2.00$ on the Euclidean basket,
and its extrapolated price agrees with that of the whitened solver to
$4.4 \times 10^{-8}$ of the price. The first order is therefore a property of the mixed
stencil, not of finite differences on curved domains. On the three curved contracts the
extrapolated prices of the two solvers agree to within the extrapolation steps of the
$\xvec$-space solver, which are $30$ to $2\,000$ times those of the whitened solver.
\end{remark}

\subsection{Monte Carlo benchmark}
\label{sec:mc}

The Monte Carlo benchmark simulates exact log-normal increments with $500$ time steps;
a run of $2 \times 10^6$ paths consists of $10^6$ antithetic pairs. Each path carries a
survival weight, which is multiplied at every step by the probability
$1 - \exp\!\big(-2 d_k d_{k+1} / (\sigma_n^2 \Delta t)\big)$ that a Brownian bridge with
variance $\sigma_n^2$ per unit time, whose end points lie at distances $d_k$ and
$d_{k+1}$ inside a half-plane, does not cross its edge; a path with an end point outside
the region gets weight zero. This replaces the barrier locally by a tangent half-plane
\citep{baldi1999, gobet2000}. For the Euclidean disc, $d$ is $R$ minus the radius in
$\xvec$, and $\sigma_n^2 = \mathbf{u}^\top\Sig\,\mathbf{u}$ along the radial direction
$\mathbf{u}$ at the midpoint of the step; for the Mahalanobis disc the same is done in
the whitened coordinates, where $\sigma_n^2 = 1$; for the rectangle the factors of the
four edges, with $\sigma_n^2 = \Sigma_{ii}$, are multiplied, which treats crossings of
different edges within one step as independent. The correction removes the leading
$\sqrt{\Delta t}$ term of the monitoring bias but not all of it. The remaining bias at
$500$ steps is not part of the standard errors below. Estimated from paths coupled across
$250$, $500$, $1000$ and $2000$ steps, with the bias beyond $2000$ steps extrapolated at
first order, it is at most $0.4$ standard errors of the reference on five contracts and
$+0.055\% \pm 0.029\%$, or $1.6$ standard errors, on the tight Euclidean basket. The reference price of each contract is the mean of
twenty independent runs of $2 \times 10^6$ paths, $4 \times 10^7$ paths in total, and its
standard error (SEM) is computed from the twenty run means. Five of the runs were made
earlier for the same contracts and fifteen were added with the same estimator; a repeated
earlier run reproduces its stored value to within $3 \times 10^{-9}$. Compared with the five
runs alone, the twenty runs reduce the standard error by a factor of $1.6$ to $1.9$ and
estimate it with nineteen degrees of freedom instead of four. Deltas are estimated with common random numbers and bumps of
$1\%$ of spot. Higher-order sensitivities are not estimated by simulation: the knockout
indicator is discontinuous, so second differences of simulated prices are too noisy to
be informative, and naive pathwise differentiation of the indicator does not apply;
conditional smoothing, bridge-based and likelihood-ratio estimators could provide them
\citep[Ch.~7]{glasserman2004} but are not used here.

\subsection{The PDE residual test}
\label{sec:residual}

A correct price and its Greeks satisfy the pricing equation \eqref{eq:pde-x} written in
spot variables,
\begin{equation}
r_{\mathrm{PDE}} = \Theta + \tfrac{1}{2}\sigma_1^2 S_1^2\,\Gamma_{11}
  + \tfrac{1}{2}\sigma_2^2 S_2^2\,\Gamma_{22} + \rho\,\sigma_1\sigma_2 S_1S_2\,\Gamma_{12}
  + r S_1\Delta_1 + r S_2 \Delta_2 - rV = 0 .
\label{eq:residual}
\end{equation}
The relative residual
\begin{equation*}
\tilde r_{\mathrm{PDE}} = \frac{|r_{\mathrm{PDE}}|}{\max\big\{|\Theta|,\
  |\tfrac{1}{2}\sigma_1^2 S_1^2\Gamma_{11}|,\ |\tfrac{1}{2}\sigma_2^2 S_2^2\Gamma_{22}|,\
  |\rho\sigma_1\sigma_2 S_1S_2\Gamma_{12}|,\ |rS_1\Delta_1|,\ |rS_2\Delta_2|,\ |rV|\big\}}
\end{equation*}
divides by the largest of the seven terms of \eqref{eq:residual}, one for each of the
six spot derivatives and one for the price, so that it is comparable across contracts,
and it is evaluated at the valuation spot. The test needs no external reference: it
checks six derivatives against one another and against the price.

By Remark~\ref{cor:residual} the test means different things for different bases.
To separate the basis from the payoff, the residual is also evaluated mode by mode. For
each of the lowest modes, the relative residual
$\|\mathcal{A}\Psi + \tfrac{1}{2}\lambda^2\Psi\| / \|\tfrac{1}{2}\lambda^2\Psi\|$ is
computed, where $\mathcal{A}$ is the operator that the basis diagonalises
($\tfrac{1}{2}\Delta$ in $\zvec$ for Mathieu and Bessel, $\mathcal{L}$ in $\xvec$ for
Fourier) and the norm is the discrete $\ell^2$ norm over $16$ interior points ($20$ for
the comparison at a common step in Section~\ref{sec:residual-results}). The points are
drawn at random, with a fixed seed, from a $6 \times 6$ ($7 \times 7$) tensor grid in the
natural coordinates of the basis: $(\mu, \nu)$ on the ellipse, $(r, \theta)$ on the disc
and $(x_1, x_2)$ on the rectangle. The radial coordinate, or each coordinate on the
rectangle, is uniform over the central $56\%$ of its range, inset by $22\%$ at each
end, and the angle is uniform over $[0, 2\pi)$. The second derivatives in $\mathcal{A}\Psi$ are evaluated by
central differences, and $\varepsilon$ denotes the step of that difference stencil, in
$\zvec$ or in $\xvec$ respectively. Each basis is tested against its own operator;
testing it against the other formulation would measure a mismatch of coordinates rather
than a defect. The control is the dependence on $\varepsilon$. A residual that is
truncation error of the second-order stencil falls by a factor of $16$ when
$\varepsilon$ is quartered, whereas a structural residual does not change.

\subsection{Sealed holdouts}
\label{sec:holdout-protocol}

Every production contract has been tuned to some degree, through its mode counts,
quadrature orders and tolerances, so agreement on those contracts is weak evidence that
the method generalises, in the same way that in-sample fit is weak evidence in
statistical modelling. A sealed holdout is a configuration that is written down before
any tuning, is never inspected or debugged against, and is evaluated once at the frozen
production settings, with the outcome reported whatever it is, in the manner of
pre-registration in empirical science \citep{nosek2018}. Each evaluation applies
six pre-registered gates to the pricer: the conditioning of the
basis, the price against Monte Carlo, the price against finite differences, each delta
against common-random-number Monte Carlo, and the pointwise residual.
Appendix~\ref{app:holdouts} lists the gates and the holdout parameters. The gates are
screening criteria: the $30\%$ bound on the deltas and the absolute floor of the
finite-difference gate are loose, and the accuracy claims of this paper rest on the
errors reported with the results rather than on passing the gates. The holdouts differ from the production contracts in their volatilities,
correlation, rate, maturity, strike, basket weights and barrier radius, and hence in
the eccentricity of the transformed ellipse.

\section{Results}
\label{sec:results}

\subsection{Prices}
\label{sec:prices}

Table~\ref{tab:prices} compares the spectral prices with both benchmarks. Panel (a) gives
the difference from the Monte Carlo mean in percent and in units of the standard error of
the mean of the twenty runs of Section~\ref{sec:mc}. A price is accepted when it lies
within three standard errors, the tolerance of the pre-registered price gate of
Section~\ref{sec:holdout-protocol}. Panel (b) gives the difference from the extrapolated
finite-difference price in percent and in units of the extrapolation step $e$ of
Section~\ref{sec:fdm}. Since $e$ is not an uncertainty, panel (b) has no acceptance
threshold: a ratio above one means that the reference resolves the difference, and the
colours grade the size of the difference in percent.

\begin{table}[H]
\centering
\caption{Prices of the six contracts against both benchmarks; differences are the
spectral price minus the reference, in percent of the reference and as a multiple of a
scale. (a)~Monte Carlo (MC): mean of twenty runs of $2 \times 10^6$ paths; the scale is
the standard error of the mean (SEM). (b)~Finite differences (FD): Richardson extrapolation $V_R$ from
$m = 80$, $160$ and $320$ in whitened coordinates on the curved barriers and from
$N = 160$, $320$ and $640$ in log-return coordinates on the rectangles
(Section~\ref{sec:fdm}); the scale is the extrapolation step $e$, which is not an
uncertainty. In both panels the percentage column is coloured. In (a) the colour
follows the multiple of the SEM: \good{green}, within $2$ SEM; \fair{orange}, $2$ to $3$
SEM; \poor{red}, beyond $3$ SEM, the acceptance threshold. In (b) it follows the size of
the difference: \good{green}, below $0.01\%$; \fair{orange}, $0.01\%$ to $0.05\%$;
\poor{red}, above $0.05\%$; unlike the Monte Carlo threshold, these bands were not fixed
in advance. Differences are computed from unrounded values.}
\label{tab:prices}
\footnotesize
\setlength{\tabcolsep}{5pt}
\begin{tabular}{@{}lrrrrr@{}}
\toprule
\multicolumn{6}{@{}l}{\textbf{(a) Against Monte Carlo}} \\[1pt]
\textbf{Contract} & \textbf{Spectral} & \textbf{MC mean} & \textbf{SEM} & \textbf{Diff.\ (\%)}
  & \textbf{Diff.\ (SEM)} \\
\midrule
Euclidean basket & $18.98997$ & $18.98756$ & $0.0034$ & \good{$+0.013$} & $+0.71$ \\
Euclidean, tight & $4.43674$ & $4.43785$ & $0.0015$ & \good{$-0.025$} & $-0.73$ \\
Mahalanobis basket & $10.72988$ & $10.72765$ & $0.0034$ & \good{$+0.021$} & $+0.66$ \\
Double no-touch & $0.218904$ & $0.218883$ & $8.2\times10^{-5}$ & \good{$+0.009$} & $+0.25$ \\
Spread call & $6.79016$ & $6.78654$ & $0.0013$ & \fair{$+0.053$} & $+2.69$ \\
Worst-of call & $10.44635$ & $10.44640$ & $0.0013$ & \good{$-0.001$} & $-0.04$ \\
\midrule
\multicolumn{6}{@{}l}{\textbf{(b) Against finite differences}} \\[1pt]
\textbf{Contract} & \textbf{Spectral} & \textbf{FD, $V_R$} & \textbf{$e$}
  & \textbf{Diff.\ (\%)} & \textbf{Diff.\ ($e$)} \\
\midrule
Euclidean basket & $18.98997$ & $18.99029$ & $1.5\times10^{-4}$ & \good{$-0.0017$} & $-2.1$ \\
Euclidean, tight & $4.43674$ & $4.43678$ & $3.0\times10^{-5}$ & \good{$-0.0008$} & $-1.2$ \\
Mahalanobis basket & $10.72988$ & $10.72990$ & $4.0\times10^{-6}$ & \good{$-0.0002$} & $-5.2$ \\
Double no-touch & $0.218904$ & $0.218929$ & $9.4\times10^{-8}$ & \fair{$-0.011$} & $-269$ \\
Spread call & $6.79016$ & $6.78458$ & $4.0\times10^{-4}$ & \poor{$+0.082$} & $+14$ \\
Worst-of call & $10.44635$ & $10.44604$ & $2.9\times10^{-4}$ & \good{$+0.0030$} & $+1.1$ \\
\bottomrule
\end{tabular}
\end{table}

Against Monte Carlo every spectral price lies within $0.06\%$ of the reference and within
the acceptance threshold. Five lie within two standard errors; the spread call, at
$2.7$ standard errors, is the one orange cell, and its difference of $+0.053\%$ has the
same sign and a similar size as its difference from the finite-difference reference, the
truncation error discussed below. Against the extrapolated finite differences the
Mathieu and Bessel prices differ by $-0.0017\%$, $-0.0008\%$ and $-0.0002\%$, one to five
extrapolation steps. The reference therefore resolves these differences, and they come
from the quadrature of the projection: with its nodes doubled in each direction, the
differences fall to $1.2 \times 10^{-6}$, $8.9 \times 10^{-7}$ and $9.8 \times 10^{-7}$
of the price (see also Table~\ref{tab:refinement}).
The extrapolation steps are $4 \times 10^{-7}$ to $8 \times 10^{-6}$ of the price.

On the curved barriers the valuation spot is the centre of the domain, where only part of
each basis enters the price: $J_n(0) = 0$ for $n \ge 1$, and at the centre of the ellipse
every $\mathrm{Se}_n$ vanishes, as does $\mathrm{ce}_n$ for odd $n$, so $5$ of the $55$
Bessel modes and $34$ of the $122$ Mathieu modes of the Euclidean basket contribute there. The comparison was
therefore repeated at twelve further spots per contract, at $30\%$, $60\%$ and $90\%$ of
the distance to the barrier along four directions, each against a reference extrapolated
from the same four solutions. The largest differences are $-0.0032\%$ for the Euclidean
basket, $-0.0011\%$ for the tight basket and $-0.0003\%$ for the Mahalanobis basket. All
$36$ differences are negative, as at the centre.

\begin{remark}[Differences on the rectangles]
\label{rem:rectangles}
The differences on the rectangles in Table~\ref{tab:prices} come from the trapezoidal
quadrature of the coefficients and from the Galerkin eigenpairs; the truncated modes are
damped at $T = 1$ by a factor of $e^{-14}$ or less, which makes truncation an unlikely
source without bounding it. For the double no-touch the quadrature dominates: refining it
from $120$ to $960$ points per side reduces the difference from $-0.011\%$ to
$-0.0005\%$. For the spread call the basis dominates: at $\rho = 0$, where the modes are
exact sine products, the same contract agrees with finite differences to within
$0.0002\%$, while with correlated assets the Galerkin prices converge algebraically and
not monotonically (see Section~\ref{sec:refinement} for the cause). The truncated domains matter little for the spread call, whose price
with $K = 0$ lies $0.006\%$ below Margrabe's formula for the untruncated exchange option,
but they do for the worst-of call: raising its upper edges from $\ln 0.6 + 1.5$ to
$\ln 0.6 + 2.0$ raises the finite-difference price by $0.70\%$, and a further step to
$\ln 0.6 + 2.5$ by $0.002\%$, so the priced contract is the truncated one of
Table~\ref{tab:contracts}. On the rectangles the spectral prices are therefore not more
accurate than the finite-difference reference.
\end{remark}

\subsection{Greeks}
\label{sec:greek-results}

Table~\ref{tab:greeks} lists the nine sensitivities of each contract from the spectral
method and from finite differences, together with the two common-random-number Monte
Carlo deltas of the Euclidean basket.

Fifty-two of the fifty-four comparisons with finite differences fall in the green band,
and both Monte Carlo deltas lie within one standard error. On the curved barriers every
spectral Greek agrees with the reference to within $0.06\%$, the largest difference
being that of the near-zero $\Delta_1$ of the tight basket. The two cells outside the
green band are the gammas of the spread call, $\Gamma_{11}$ at $-8.3\%$ and
$\Gamma_{22}$ at $-2.8\%$. Section~\ref{sec:refinement} shows that these are errors of
the spectral gamma: a price error below $0.1\%$ does not imply a gamma error of the same
size. The other Greeks on the rectangles lie within $1.6\%$ of the reference.

The vegas of the Mahalanobis basket in Table~\ref{tab:greeks} move the barrier with the
bumped covariance (Section~\ref{sec:greek-defs}). With the barrier held at the base
covariance instead, the finite differences give $\mathcal{V}_1 = -74.07$ and
$\mathcal{V}_2 = -48.49$, against $7.71$ and $4.98$ with the barrier moving; the three
grids agree to within $0.02\%$. The two conventions differ in sign and
by an order of magnitude. With the barrier moving, the survival region in whitened
coordinates is the same disc for every volatility, so a bump acts mainly through the
payoff and the drift; with the barrier fixed, a higher volatility also makes a knockout
more likely. For a written contract, whose barrier is fixed, the second pair is the
relevant one, and the spectral method of this paper does not provide it for this
contract.

\begin{table}[H]
\centering
\caption{Greeks at the valuation spot; vegas and rho per unit of volatility and rate,
theta per year. Spectral: analytic deltas and theta, gammas from central differences of
the analytic gradient, vegas from four re-solved markets, rho from two projections on the
fitted basis. Finite differences (FD): spot Greeks from one solve per grid, vegas and rho
from re-solved markets, all extrapolated (Section~\ref{sec:fdm}). Monte Carlo (MC):
common-random-number deltas from $2 \times 10^6$ paths; $0.2722(20)$ means $0.2722$ with
standard error $0.0020$. The Mahalanobis vegas move the barrier with $\Sig$
(Section~\ref{sec:greek-defs}). Colours grade the relative difference between each
spectral value and the FD value below it: \good{green}, at most $2\%$; \fair{orange},
$2\%$ to $5\%$; \poor{red}, above $5\%$; for the MC deltas, at most $2$, $2$ to $3$ and
more than $3$ standard errors.}
\label{tab:greeks}
\footnotesize
\setlength{\tabcolsep}{3.2pt}
\begin{tabular}{@{}lrrrrrrrrr@{}}
\toprule
 & $\Delta_1$ & $\Delta_2$ & $\Gamma_{11}$ & $\Gamma_{22}$ & $\Gamma_{12}$ & $\Theta$
 & $\mathcal{V}_1$ & $\mathcal{V}_2$ & $\varrho$ \\
\midrule
\rowcolor{black!7}\multicolumn{10}{@{}l}{\textbf{Euclidean basket}} \\
Spectral & \good{$0.2720$} & \good{$0.1043$} & \good{$-0.01745$} & \good{$-0.01911$} & \good{$-0.002335$} & \good{$11.86$} & \good{$-38.02$} & \good{$-63.91$} & \good{$30.84$} \\
FD       & \good{$0.2720$} & \good{$0.1043$} & \good{$-0.01745$} & \good{$-0.01911$} & \good{$-0.002335$} & \good{$11.86$} & \good{$-38.03$} & \good{$-63.90$} & \good{$30.84$} \\
MC       & \good{$0.2722(20)$} & \good{$0.1022(27)$} &  &  &  &  &  &  &  \\
\rowcolor{black!7}\multicolumn{10}{@{}l}{\textbf{Euclidean basket, tight}} \\
Spectral & \good{$-0.000958$} & \good{$-0.003784$} & \good{$-0.01768$} & \good{$-0.01375$} & \good{$0.002296$} & \good{$9.28$} & \good{$-30.73$} & \good{$-41.40$} & \good{$0.134$} \\
FD       & \good{$-0.000959$} & \good{$-0.003784$} & \good{$-0.01768$} & \good{$-0.01375$} & \good{$0.002296$} & \good{$9.28$} & \good{$-30.73$} & \good{$-41.40$} & \good{$0.134$} \\
\rowcolor{black!7}\multicolumn{10}{@{}l}{\textbf{Mahalanobis basket}} \\
Spectral & \good{$-0.003760$} & \good{$0.1006$} & \good{$-0.04627$} & \good{$-0.02077$} & \good{$0.01473$} & \good{$14.23$} & \good{$7.72$} & \good{$4.98$} & \good{$9.16$} \\
FD       & \good{$-0.003760$} & \good{$0.1006$} & \good{$-0.04627$} & \good{$-0.02077$} & \good{$0.01473$} & \good{$14.23$} & \good{$7.71$} & \good{$4.98$} & \good{$9.16$} \\
\rowcolor{black!7}\multicolumn{10}{@{}l}{\textbf{Double no-touch}} \\
Spectral & \good{$-0.001091$} & \good{$-0.001195$} & \good{$-0.001165$} & \good{$-0.000756$} & \good{$0.000256$} & \good{$0.437$} & \good{$-2.05$} & \good{$-1.70$} & \good{$-0.382$} \\
FD       & \good{$-0.001091$} & \good{$-0.001187$} & \good{$-0.001152$} & \good{$-0.000755$} & \good{$0.000257$} & \good{$0.437$} & \good{$-2.05$} & \good{$-1.70$} & \good{$-0.382$} \\
\rowcolor{black!7}\multicolumn{10}{@{}l}{\textbf{Spread call}} \\
Spectral & \good{$0.4194$} & \good{$-0.3124$} & \poor{$0.01374$} & \fair{$0.01194$} & \good{$-0.01354$} & \good{$-5.27$} & \good{$8.82$} & \good{$22.70$} & \good{$3.82$} \\
FD       & \good{$0.4172$} & \good{$-0.3118$} & \poor{$0.01498$} & \fair{$0.01229$} & \good{$-0.01356$} & \good{$-5.27$} & \good{$8.95$} & \good{$22.65$} & \good{$3.76$} \\
\rowcolor{black!7}\multicolumn{10}{@{}l}{\textbf{Worst-of call}} \\
Spectral & \good{$0.2962$} & \good{$0.2405$} & \good{$-0.004390$} & \good{$-0.004879$} & \good{$0.01085$} & \good{$-2.64$} & \good{$5.09$} & \good{$-1.09$} & \good{$43.26$} \\
FD       & \good{$0.2965$} & \good{$0.2407$} & \good{$-0.004432$} & \good{$-0.004863$} & \good{$0.01080$} & \good{$-2.64$} & \good{$5.09$} & \good{$-1.09$} & \good{$43.25$} \\
\bottomrule
\end{tabular}
\end{table}

The same bases give the first-passage quantities of Remark~\ref{rem:survival}. For the
Euclidean basket the survival probability to $T$ is $0.7127$, within $0.4$ standard errors
of a Monte Carlo estimate, and the knock-out hazard rate rises from $0.63$ per year at $T$
to its limit $\kappa_1 = 0.755$.

\begin{figure}[t]
\centering
\includegraphics[width=\textwidth]{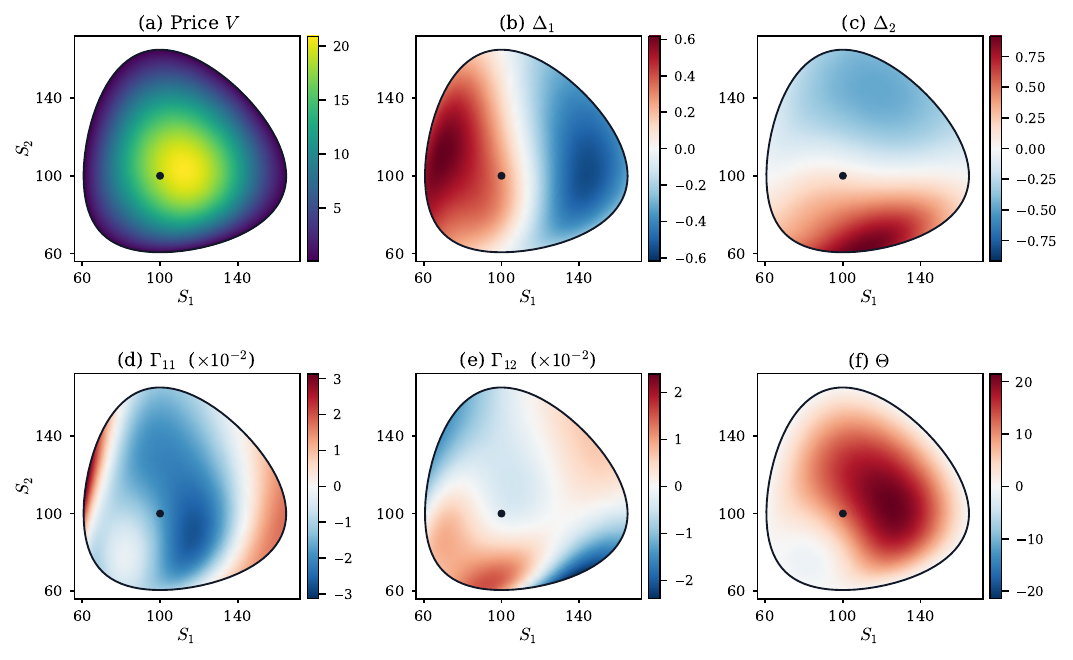}
\caption{Price and spot Greeks of the Euclidean basket across the survival region, in
spot coordinates. The deltas and theta are analytic and the gammas are central
differences of the analytic gradient, evaluated on a polar grid of $1\,321$ spots from one cold
solve. The dot marks the valuation spot; the curve is the barrier
$x_1^2 + x_2^2 = 0.5^2$.}
\label{fig:surfaces}
\end{figure}

Because the Greeks come from a closed-form expression, they can be evaluated anywhere in
the survival region without a new solve. Figure~\ref{fig:surfaces} shows the price and
five spot Greeks of the Euclidean basket on $1\,321$ spots covering the disc, each from
one call of the solver after a single cold solve; the whole map took $96$ seconds, or
$0.073$ seconds per spot. One finite-difference solve gives the same quantities at
every node of its grid, and reading them at a further spot costs about
$6.5 \times 10^{-4}$ seconds (Section~\ref{sec:cost}).

\subsection{Cost}
\label{sec:cost}

\begin{figure}[H]
\centering
\includegraphics[width=\textwidth]{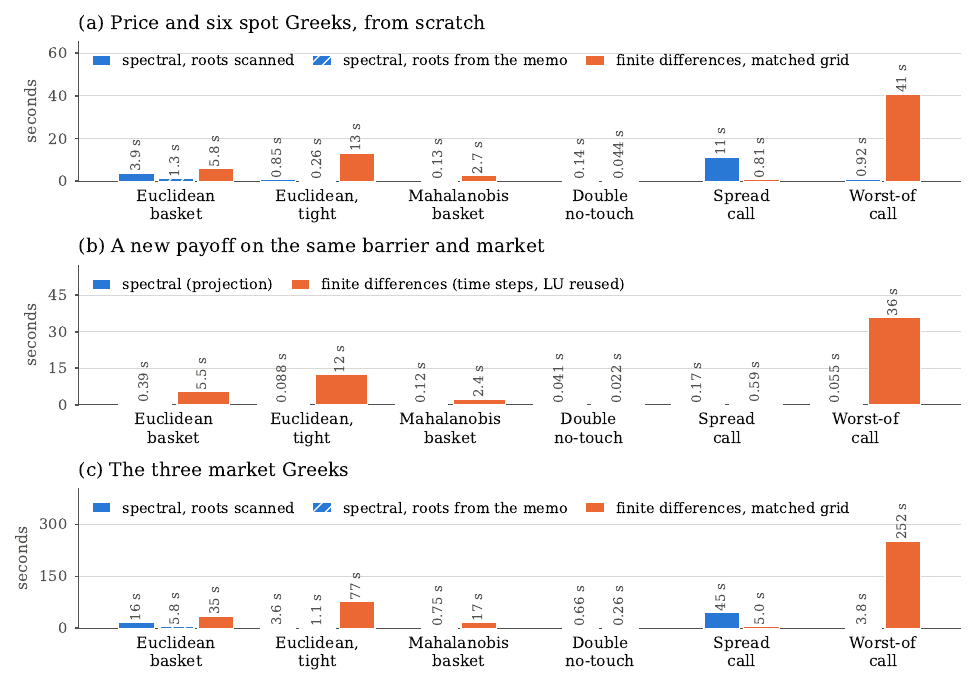}
\caption{The costs of Table~\ref{tab:cost} on a linear scale, each bar labelled with its
value: (a)~the price and its six spot Greeks from scratch; (b)~a new payoff on the same
barrier and market; (c)~the three market Greeks. Spectral with its roots scanned (blue) and
from the memo (hatched, Mathieu contracts); finite differences on the matched grid
(orange). Monte Carlo is left out; Table~\ref{tab:cost} gives its cost.}
\label{fig:cost-tasks}
\end{figure}

Table~\ref{tab:cost} compares the cost of three tasks, with the finite differences on the
coarsest grid that matches the spectral price error, and Figure~\ref{fig:cost-tasks} shows
the same costs. Timings are single-threaded medians of five runs after a discarded
warm-up, on the machine described under Reproducibility.

From scratch, the spectral method with its roots scanned is faster than the finite
differences on the curved barriers, by $1.5$ times on the Euclidean basket and $15$ to $21$
times on the tight basket and the disc. On the rectangles it depends on the contract: the
Fourier--Galerkin solve is $44$ times faster on the worst-of call ($0.92$ against $40.8$
seconds) but $3$ and $14$ times slower on the double no-touch and the spread call. A new
payoff costs one projection on a solved basis but most of a solve on a stored grid, which
favours the spectral method on five of the six contracts; on the small grid of the double
no-touch the time steps ($0.022$ seconds) cost less than the projection ($0.041$ seconds).
A further spot is
cheaper on the grid: about $6.5 \times 10^{-4}$ seconds, against $1.4 \times 10^{-3}$ to
$0.071$ seconds on a solved basis. Monte Carlo, at $52$ to $157$ seconds for one price,
serves as an independent check rather than as a competitor.

\begin{table}[H]
\centering
\caption{Cost in seconds. From scratch: the price and its six spot Greeks. Spectral: the
cold solve, with its Mathieu roots scanned, and one valuation. Memo: the same with the roots
of an earlier solve of the same shape kept in memory, the implementation's default; for the
market Greeks, the bumped shapes were scanned by an earlier call. FD: one finite-difference
solve with the Greeks read from it, on the coarsest grid of a downward scan whose price
error has come down to that of the spectral price (Figure~\ref{fig:cost-accuracy}). MC: one
Monte Carlo run of $2 \times 10^6$ paths for the price alone, timed with the default
threading, at a standard error of $5 \times 10^{-4}$ to $1.4 \times 10^{-3}$ of the price.
New payoff: another payoff on the same barrier and market; spectral, one projection; FD,
the time steps, with the matrix and its LU factors reused. Market Greeks: the two vegas and
rho; spectral, four re-solved markets and two projections; FD, six solves on the same
grid. Spectral values are coloured by their ratio to the FD value of the same task:
\good{green}, more than twice as fast; \fair{orange}, within a factor of two; \poor{red},
more than twice as slow.}
\label{tab:cost}
\footnotesize
\setlength{\tabcolsep}{3.6pt}
\begin{tabular}{@{}llrrrrrrrrr@{}}
\toprule
& & \multicolumn{4}{c}{\textbf{From scratch}} & \multicolumn{2}{c}{\textbf{New payoff}}
  & \multicolumn{3}{c}{\textbf{Market Greeks}} \\
\cmidrule(lr){3-6}\cmidrule(lr){7-8}\cmidrule(l){9-11}
\textbf{Contract} & \textbf{FD grid} & \textbf{Spectral} & \textbf{Memo} & \textbf{FD}
  & \textbf{MC} & \textbf{Spectral} & \textbf{FD} & \textbf{Spectral} & \textbf{Memo}
  & \textbf{FD} \\
\midrule
Euclidean basket   & $m = 230$ & \fair{$3.86$} & \good{$1.27$} & $5.81$ & $65.7$ & \good{$0.39$} & $5.48$ & \good{$16.2$} & \good{$5.79$} & $35.4$ \\
Euclidean, tight   & $m = 290$ & \good{$0.85$} & \good{$0.26$} & $13.1$ & $85.1$ & \good{$0.088$} & $12.4$ & \good{$3.61$} & \good{$1.15$} & $77.3$ \\
Mahalanobis basket & $m = 150$ & \good{$0.13$} & -- & $2.74$ & $51.6$ & \good{$0.12$} & $2.39$ & \good{$0.75$} & -- & $16.5$ \\
Double no-touch    & $N = 60$ & \poor{$0.14$} & -- & $0.044$ & $95.1$ & \fair{$0.041$} & $0.022$ & \poor{$0.66$} & -- & $0.26$ \\
Spread call        & $N = 180$ & \poor{$11.4$} & -- & $0.81$ & $121$ & \good{$0.17$} & $0.59$ & \poor{$45.4$} & -- & $5.02$ \\
Worst-of call      & $N = 640$ & \good{$0.92$} & -- & $40.8$ & $157$ & \good{$0.055$} & $35.8$ & \good{$3.83$} & -- & $252$ \\
\bottomrule
\end{tabular}
\end{table}

The Mathieu cold solve of the Euclidean basket spends about $2.6$ of its $3.8$ seconds on
the root scan. The roots depend on the shape of the transformed ellipse, through $\mu_0$ in
\eqref{eq:root}, and on the scan limit $q_{\max}$, so the implementation keeps the roots of
each shape in memory up to the largest limit scanned: a later solve of the same shape with
a smaller limit takes its roots from memory, and one with a larger limit extends the stored
scan, with prices bit-identical to those of a fresh scan. Within one session this covers
every payoff, strike, maturity and rate on the same covariance matrix, and usually another
radius, which can change the last bit of $\mu_0$ and then costs one more scan. A new
volatility ratio or correlation needs a new scan, as do the bumped markets of the vegas
the first time ($16$ seconds). With the memo the Mathieu solve from scratch costs
$1.3$ seconds on the Euclidean basket and $0.26$ seconds on the tight basket, and the
market Greeks $5.8$ and $1.2$ seconds, $4.6$ to $67$ times less than the finite
differences on the matched grids.

\begin{figure}[H]
\centering
\includegraphics[width=\textwidth]{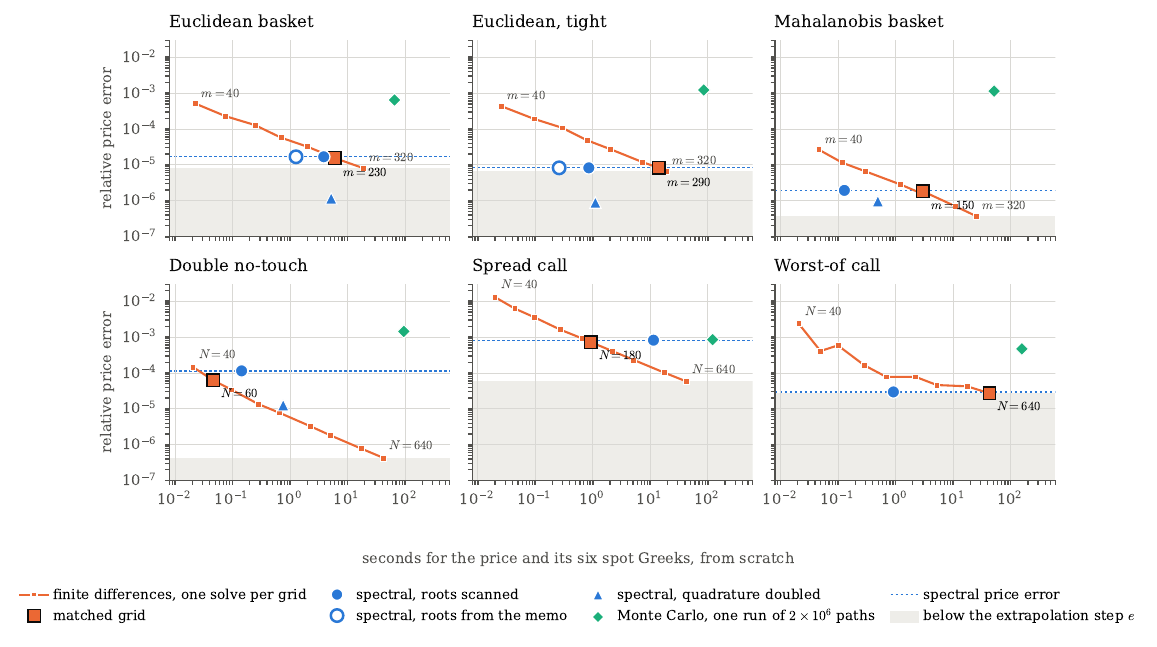}
\caption{Relative price error against the cost of the price and its six spot Greeks from
scratch. Finite differences: one solve per grid, with the matched grid of
Table~\ref{tab:cost} outlined; spectral: production settings with the roots scanned and
from the memo, and with the quadrature doubled; Monte Carlo: one reference run of
$2 \times 10^6$ paths, with its standard error as the error, timed with the default
threading. The dashed line is the spectral price error; errors in the shaded band lie
below the extrapolation step $e$ of the reference and are not resolved.}
\label{fig:cost-accuracy}
\end{figure}

In Figure~\ref{fig:cost-accuracy} the finite-difference curve meets the spectral price
error at the matched grid; doubling the spectral quadrature lowers the curved-barrier error
to about $10^{-6}$; and one Monte Carlo run has a standard error of $5 \times 10^{-4}$ to
$1.4 \times 10^{-3}$ of the price. A further maturity at a visited spot costs
$1.7 \times 10^{-4}$ to $4.9 \times 10^{-4}$ seconds on the Mathieu and Bessel bases, within the limits of
Section~\ref{sec:refinement}.

\subsection{Residual tests}
\label{sec:residual-results}

Table~\ref{tab:residual} reports both residual tests of Section~\ref{sec:residual}; in
the per-mode test, $\varepsilon$ is the step of the central-difference stencil that
evaluates the operator, and $a_{12} = \rho\sigma_1\sigma_2$ is the mixed-derivative coefficient
of \eqref{eq:gauged}. At the level of the price, the Mathieu and Bessel contracts
satisfy \eqref{eq:residual} to
between $1.8 \times 10^{-8}$ and $8.0 \times 10^{-8}$, which is the truncation floor of
the $10^{-4}$ gamma step, while the Fourier contracts return $6 \times 10^{-3}$ to
$8 \times 10^{-2}$. The prices of all six nevertheless agree with Monte Carlo to within
three standard errors (Table~\ref{tab:prices}), so the price-level residual separates the
contracts by basis and not by accuracy.

The per-mode test confirms Propositions~\ref{prop:pointwise} and~\ref{prop:weak}. The Mathieu
and Bessel residuals fall by a factor of $16.00$ to $16.02$ when the finite-difference step
is quartered, the signature of pure truncation error in a second-order stencil: the
measured value is the error of the stencil, and at the sampled points the residual of
the modes themselves lies below it. This is a sampled consistency check, not a bound on
all errors of the special functions over the domain. The Fourier residuals do not change
($0.98$ to $1.00$), so they are structural; at a common step of $\varepsilon = 2 \times
10^{-3}$ the two groups are separated by a factor of about $3\,200$. The correlation sweep
tests the prediction of Proposition~\ref{prop:weak} directly: the Fourier residual grows
roughly in proportion to $a_{12}$, and when $a_{12} = 0$ it becomes a truncation error
with the refinement ratio of $16.00$, as for the curvilinear bases. The Fourier residual
also decreases, slowly, as modes are added: on the double-no-touch market with $\rho = 0.5$ it
falls from $3.5 \times 10^{-2}$ at $100$ modes to $1.1 \times 10^{-2}$ at $900$. The
pointwise residual is therefore a valid gate for the Mathieu and Bessel expansions and
is not one for the Fourier expansion with correlated assets, whose prices are
established by the external benchmarks of Table~\ref{tab:prices}.

\begin{table}[H]
\centering
\caption{Residual tests. Price level: relative residual \eqref{eq:residual} at the spot
for the spectral Greeks and for the finite-difference Greeks of the finest grid, there
with theta from a second-order backward difference in time (theta read from the
semi-discrete equation satisfies it by construction), and the spectral price minus Monte
Carlo in standard errors (Table~\ref{tab:prices}). Per mode: median over the four lowest
modes of the relative operator residual, with the operator evaluated by central
differences of step $\varepsilon = 4\times10^{-3}$ and $10^{-3}$, and the ratio of the
two. The last three rows repeat
the per-mode test on the double-no-touch market with the correlation, and hence
$a_{12}$, varied; $a_{12} = \rho\sigma_1\sigma_2$ is the coefficient of the mixed
derivative in \eqref{eq:gauged}, which the Fourier basis keeps and whitening removes
(Section~\ref{sec:geometry}).}
\label{tab:residual}
\footnotesize
\setlength{\tabcolsep}{4.5pt}
\begin{tabular}{@{}lrrrrrrr@{}}
\toprule
& & \multicolumn{3}{c}{\textbf{Price level}} & \multicolumn{3}{c}{\textbf{Per mode}} \\
\cmidrule(lr){3-5} \cmidrule(l){6-8}
\textbf{Contract} & $a_{12}$ & \textbf{Spectral} & \textbf{FD} & \textbf{vs MC (SEM)}
  & $\varepsilon = 4\!\times\!10^{-3}$ & $\varepsilon = 10^{-3}$ & \textbf{Ratio} \\
\midrule
\multicolumn{8}{@{}l}{\textit{Mathieu and Bessel bases}} \\
Euclidean basket   & $0.030$  & $1.8\times10^{-8}$ & $5.1\times10^{-7}$ & $+0.71$ & $3.3\times10^{-6}$ & $2.0\times10^{-7}$ & $16.02$ \\
Euclidean, tight   & $0.030$  & $8.0\times10^{-8}$ & $9.5\times10^{-7}$ & $-0.73$ & $9.0\times10^{-6}$ & $5.6\times10^{-7}$ & $16.00$ \\
Mahalanobis basket & $0.030$  & $6.8\times10^{-8}$ & $2.2\times10^{-7}$ & $+0.66$ & $6.6\times10^{-6}$ & $4.1\times10^{-7}$ & $16.00$ \\
\multicolumn{8}{@{}l}{\textit{Fourier--Galerkin basis}} \\
Double no-touch    & $0.020$  & $7.4\times10^{-3}$ & $5.0\times10^{-6}$ & $+0.25$ & $1.3\times10^{-2}$ & $1.4\times10^{-2}$ & $0.98$ \\
Spread call        & $0.0525$ & $7.9\times10^{-2}$ & $1.3\times10^{-4}$ & $+2.69$ & $9.9\times10^{-3}$ & $9.9\times10^{-3}$ & $1.00$ \\
Worst-of call      & $0.0375$ & $6.4\times10^{-3}$ & $3.0\times10^{-5}$ & $-0.04$ & $1.4\times10^{-2}$ & $1.4\times10^{-2}$ & $1.00$ \\
\multicolumn{8}{@{}l}{\textit{Fourier--Galerkin basis, double-no-touch market with $\rho$ varied}} \\
$\rho = 0.50$      & $0.025$  & & & & $1.8\times10^{-2}$ & $1.9\times10^{-2}$ & $0.98$ \\
$\rho = 0.25$      & $0.0125$ & & & & $7.2\times10^{-3}$ & $7.3\times10^{-3}$ & $0.98$ \\
$\rho = 0$         & $0$      & & & & $1.9\times10^{-4}$ & $1.2\times10^{-5}$ & $16.00$ \\
\bottomrule
\end{tabular}
\end{table}

\subsection{Sealed holdouts and the projection measure}
\label{sec:holdouts}

The sealed-holdout protocol of Section~\ref{sec:holdout-protocol} was applied to three
Mathieu configurations, whose parameters are listed in Appendix~\ref{app:holdouts}.
Holdout A was written down before any tuning and evaluated once with a construction
that used SciPy's angular Mathieu functions, radial functions from the cosh series of
Remark~\ref{rem:library}, the unweighted fit \eqref{eq:collocation} and a payoff
pre-smoothed over $0.5\%$ of $T$. It returned $37.978$ against $37.107 \pm 0.019$ from
Monte Carlo and $37.111$ from finite differences, an error of $2.35\%$, or $46.6$
standard errors. Every internal check passed, including a pointwise residual of
$1.9 \times 10^{-7}$ and the boundary condition to machine precision, which
Remark~\ref{cor:residual} explains: the residual of a pointwise solution cannot detect a
wrong set of coefficients.

Tracing this error identified two issues: spurious roots of the scan, which entered
the basis as near-duplicate modes (Remark~\ref{rem:library}), and an instability of the
unweighted fit, which minimises the fitting error in a non-uniform measure rather than
in $\Ltwo$ (Section~\ref{sec:measure}). The tridiagonal construction of Section~\ref{sec:mathieu}
and the weighted projection \eqref{eq:galerkin} address them. Table~\ref{tab:measure}
shows the holdout price with each of them, next to the same comparison on the two
Euclidean production contracts, with the tridiagonal basis at two truncation levels.

The tridiagonal construction removes the near-duplicate modes and reduces the holdout
error from $2.35\%$ to about $0.6\%$, but with the unweighted fit the price still moves
by about $1\%$ when a sixth radial root is added, and the sign of its error changes. The
production contracts show the same instability under the unweighted fit. With the
weighted projection \eqref{eq:galerkin} all three contracts are within $0.006\%$ of the
reference and change by at most $0.002\%$ between the two columns, with no smoothing
and no retuning; the holdout price is $0.12$ Monte Carlo standard errors from the
simulation. That change comes from the finer quadrature, not from the added modes:
on the $50$-node grid the $102$-mode prices equal the $85$-mode prices to twelve
significant figures or more. The comparison adds a sixth radial root to every angular
order and leaves the angular orders unchanged, so it does not test the angular
truncation, which Section~\ref{sec:refinement} does. Both ingredients are therefore needed in this implementation: the
experiments show that this unweighted fit fails at these truncations, not that every
alternative to the weighted projection would.

\begin{table}[H]
\centering
\caption{Effect of the Mathieu construction and of the projection measure. Prices with
85 modes (five radial roots per angular order) and 102 modes (six), and in parentheses
the difference from the finite-difference reference: the extrapolated price of
Table~\ref{tab:prices} for the production contracts, and the $N = 320$ solution of the
$\xvec$-space solver of Remark~\ref{rem:xfd} ($37.1111$) for holdout A, whose Monte Carlo price is $37.1070 \pm 0.0187$. SciPy,
cosh series: the construction described in Remark~\ref{rem:library}. Rows marked
$^\ast$ also pre-smoothed the payoff over $0.5\%$ of $T$. The $102$-mode column also
refines the radial quadrature from $50$ to $60$ Gauss--Legendre nodes. These runs use the
earlier index truncation ($n \le 8$, five and six radial roots).}
\label{tab:measure}
\footnotesize
\setlength{\tabcolsep}{4.5pt}
\begin{tabular}{@{}llrr@{}}
\toprule
\textbf{Contract} & \textbf{Construction and projection} & \textbf{85 modes} & \textbf{102 modes} \\
\midrule
Euclidean basket & tridiagonal, unweighted \eqref{eq:collocation} & $18.90576$ ($-0.45\%$) & $19.17482$ ($+0.97\%$) \\
                 & tridiagonal, weighted \eqref{eq:galerkin}       & $18.98997$ ($-0.0017\%$) & $18.99013$ ($-0.0009\%$) \\
\addlinespace
Euclidean, tight & tridiagonal, unweighted \eqref{eq:collocation} & $4.42275$ ($-0.32\%$) & $4.46621$ ($+0.66\%$) \\
                 & tridiagonal, weighted \eqref{eq:galerkin}       & $4.43674$ ($-0.0008\%$) & $4.43680$ ($+0.0005\%$) \\
\addlinespace
Holdout A        & SciPy, cosh series, unweighted$^\ast$          & \multicolumn{2}{c}{$37.97773$ ($+2.34\%$), 50 modes} \\
                 & tridiagonal, unweighted$^\ast$                  & $36.88881$ ($-0.60\%$) & $37.31323$ ($+0.54\%$) \\
                 & tridiagonal, weighted \eqref{eq:galerkin}       & $37.10913$ ($-0.0054\%$) & $37.10924$ ($-0.0051\%$) \\
\bottomrule
\end{tabular}
\end{table}

Since holdout A had been used to identify these issues, it could no longer serve as a
blind test. Two further configurations, holdouts B and C, were therefore generated from
a seeded design after the construction of Section~\ref{sec:bases} had been fixed, sealed,
and evaluated once each at the production settings frozen at the time, with the index
truncation of Table~\ref{tab:measure}.
Table~\ref{tab:fresh-holdouts} reports all six gates for each.

\begin{table}[H]
\centering
\caption{The fresh sealed holdouts B and C, each evaluated once at the production
settings frozen at the time ($85$ modes by index truncation, $50 \times 96$ quadrature
nodes, no smoothing). FDM is the
$N = 320$ solution of the $\xvec$-space solver of Remark~\ref{rem:xfd} and $\delta$ the
grid difference $|V_{320} - V_{160}|$; the delta
gates compare with common-random-number Monte Carlo.
Parameters and gate definitions are in Appendix~\ref{app:holdouts}.}
\label{tab:fresh-holdouts}
\small
\setlength{\tabcolsep}{5pt}
\begin{tabular}{@{}lll@{}}
\toprule
& \textbf{Holdout B} & \textbf{Holdout C} \\
\midrule
Spectral price                     & $11.30419$ & $34.41762$ \\
Monte Carlo price $\pm$ SEM        & $11.31400 \pm 0.01196$ & $34.42036 \pm 0.01358$ \\
FDM price ($\delta$)               & $11.30388\ (0.00071)$ & $34.41720\ (0.00121)$ \\
\midrule
\multicolumn{3}{@{}l}{\textit{Gate: criterion}} \\
Basis conditioning: $\cond(G) < 10^4$                   & $1.000$ & $1.000$ \\
Price vs MC: $< 3$ SEM                                  & $0.82$ SEM & $0.20$ SEM \\
Price vs FDM: $< \max(3\delta, 0.02)$                   & $0.00031$ ($0.0027\%$) & $0.00041$ ($0.0012\%$) \\
$\Delta_1$ vs MC: relative difference $< 30\%$          & $0.1\%$ ($0.3$ SEM) & $0.1\%$ ($1.0$ SEM) \\
$\Delta_2$ vs MC: relative difference $< 30\%$          & $1.1\%$ ($1.0$ SEM) & $0.2\%$ ($0.5$ SEM) \\
Pointwise residual: $\tilde r_{\mathrm{PDE}} < 10^{-5}$ & $1.6\times10^{-7}$ & $1.9\times10^{-7}$ \\
\midrule
Gates passed                                            & 6 of 6 & 6 of 6 \\
\bottomrule
\end{tabular}
\end{table}

Both holdouts pass every gate, with prices $0.0027\%$ and $0.0012\%$ from the
finite-difference solution and $0.82$ and $0.20$ standard errors from Monte Carlo. A
third finite-difference grid at $N = 640$, computed after the evaluation and outside the
gates, shows that the $\xvec$-space scheme converges faster on these two configurations
than on the production contracts, with observed orders $p = 1.80$ and $2.03$, as
Remark~\ref{rem:xfd} leads one to expect at their small correlations; the sealed spectral
prices differ from the resulting Richardson references by $0.0002\%$ and $0.0001\%$.

\subsection{Refinement of the numerical settings}
\label{sec:refinement}

To separate the approximations inside each comparison, every numerical setting was
changed on its own from its production value, at the centre and at two of the spots of
Section~\ref{sec:prices} ($60\%$ of the distance to the barrier along $50^\circ$, $90\%$
along $80^\circ$), at $\tau = T$ and $\tau = T/4$. Table~\ref{tab:refinement} lists the
largest changes.

At $\tau = T$ the curved-barrier settings are converged. The quadrature dominates, at
$2 \times 10^{-5}$ in price and $1.4 \times 10^{-4}$ in the Greeks. The gammas change a
hundred times less each time $h$ is divided by ten, as for a second-order stencil, so
the stencil contributes about $2 \times 10^{-7}$ at $h = 10^{-4}$. The bias of a central
difference grows with the square of the bump, so the volatility bump of $0.01$ biases
the vegas by about a third of the last row: $0.2\%$ on the curved barriers at
$\tau = T$ and at most $0.8\%$ elsewhere. The rate bump changes rho by at most
$1.2 \times 10^{-5}$.

At $\tau = T/4$, against finite-difference references solved for that maturity at the
thirteen spots of Section~\ref{sec:prices}, the production prices differ by at most
$0.0031\%$ on the tight basket and $0.0050\%$ on the Mahalanobis basket, and on the
Euclidean basket by $0.0029\%$ at the centre and up to $0.040\%$ near the barrier, which
the quadrature sets: with its nodes doubled the largest difference is $0.0026\%$. The
truncation is not the limit, since the bound \eqref{eq:trunc-bound} at the centre is
$5 \times 10^{-6}$ to $1.2 \times 10^{-5}$ of the price at $\tau = T/4$ and below
$10^{-22}$ at $\tau = T$.

\begin{table}[H]
\centering
\caption{Largest change of the price and of the Greeks when one setting is changed from
its production value, over the contracts of each group and the three spots, divided by
the largest absolute value of the same quantity over the three spots. Greeks: all nine,
except the gammas for the step and the vegas for the bump. Production: on the curved
barriers the cutoff $\Lambda$ of Section~\ref{sec:bessel} and $50 \times 96$
quadrature nodes ($40 \times 96$ on the disc); on the rectangles $20$, $32$ and $50$
modes per side with $120$, $128$ and $200$ nodes for the double no-touch, the worst-of
call and the spread call; gamma step $h = 10^{-4}$; volatility bump $0.01$. More modes:
on the curved barriers $\Lambda$ raised by half ($187$, $66$ and $84$ modes), on the
rectangles $30$, $48$ and $60$ per side.}
\label{tab:refinement}
\footnotesize
\setlength{\tabcolsep}{3pt}
\begin{tabular}{@{}lrrrrrrrr@{}}
\toprule
& \multicolumn{4}{c}{\textbf{Curved barriers}} & \multicolumn{4}{c}{\textbf{Rectangles}} \\
\cmidrule(lr){2-5}\cmidrule(l){6-9}
& \multicolumn{2}{c}{$\tau = T$} & \multicolumn{2}{c}{$\tau = T/4$}
& \multicolumn{2}{c}{$\tau = T$} & \multicolumn{2}{c}{$\tau = T/4$} \\
\cmidrule(lr){2-3}\cmidrule(lr){4-5}\cmidrule(lr){6-7}\cmidrule(l){8-9}
\textbf{Setting changed} & Price & Greeks & Price & Greeks & Price & Greeks & Price & Greeks \\
\midrule
More modes & $<10^{-10}$ & $<10^{-10}$ & $4.8{\times}10^{-8}$ & $6.9{\times}10^{-6}$ & $9.3{\times}10^{-4}$ & $1.6{\times}10^{-1}$ & $1.1{\times}10^{-2}$ & $3.7{\times}10^{-1}$ \\
Quadrature $\times 2$ & $2.0{\times}10^{-5}$ & $1.4{\times}10^{-4}$ & $1.8{\times}10^{-5}$ & $1.7{\times}10^{-4}$ & $9.6{\times}10^{-5}$ & $1.1{\times}10^{-3}$ & $1.0{\times}10^{-4}$ & $1.2{\times}10^{-3}$ \\
Gamma step $10^{-5}$ & -- & $1.6{\times}10^{-7}$ & -- & $3.5{\times}10^{-7}$ & -- & $4.9{\times}10^{-7}$ & -- & $1.1{\times}10^{-6}$ \\
Volatility bump $0.02$ & -- & $5.9{\times}10^{-3}$ & -- & $1.7{\times}10^{-2}$ & -- & $2.2{\times}10^{-2}$ & -- & $1.0{\times}10^{-2}$ \\
\bottomrule
\end{tabular}
\end{table}

On the rectangles the gammas are not converged at the production mode counts. Against
finite-difference gammas from a cubic spline of the grid they differ by up to $2.1\%$
on the double no-touch, $3.0\%$ on the worst-of call and $8.3\%$ on the spread call at
$\tau = T$, and by up to $13\%$ at $\tau = T/4$; the deltas are within $0.6\%$ at
$\tau = T$. The slow rate has a simple origin. On an edge $x_1 = \text{const}$ the
solution vanishes, so the equation reduces there to
$a_{11}\partial^2_{x_1}u + a_{12}\partial_{x_1}\partial_{x_2}u = 0$, and
$\partial^2_{x_1}u$ is non-zero whenever $\rho \ne 0$, while every sine product has zero
second derivative on that edge. The coefficients then decay like $n^{-3}$ and second
derivatives converge like $1/N$ with alternating sign, which is consistent with what we
observe: $\Gamma_{11}$ of the spread call at
the centre is $+10.3\%$, $-8.3\%$, $+6.7\%$ and $-5.8\%$ from the reference with $40$,
$50$, $60$ and $70$ modes per side. The red cell of Table~\ref{tab:greeks} is
therefore an error of the spectral gamma, which lies $8.3\%$ from the extrapolated
$0.01498$; one finite-difference solve at $N = 320$ lies $0.05\%$ from it.

\section{Discussion and outlook}
\label{sec:discussion}

The results locate the method's strengths. On the curved barriers the spectral prices
agree with a second-order finite-difference reference to within $0.002\%$ and the Greeks
to within $0.06\%$; the remaining price difference is of the size of the quadrature error
(Section~\ref{sec:refinement}). On the rectangles the spectral gammas are less accurate
than those of the grid. Speed is not a general advantage. At matched accuracy one
finite-difference solve costs $1.5$ times as much as the Mathieu solve on the Euclidean
basket, $15$ times as much on the tight basket and $21$ times as much as the Bessel solve on
the disc. On the rectangles it costs $44$ times as much as the Fourier--Galerkin solve on
the worst-of call but less on the double no-touch and the spread call. What remains is
the structure of the solution. A new payoff on the same barrier costs one projection,
against a further pass of time steps, which is cheaper on every contract but the double
no-touch, whose grid is small. The expansion also fails differently from a grid, and in
this study each method helped to locate errors of the other: the first order of the
$\xvec$-space scheme of Remark~\ref{rem:xfd} and the slow convergence of the spread
gammas in Section~\ref{sec:refinement}.

The cost structure also shows where the method is weak. A price from scratch on the
spread call is dominated by its $2500$-mode Galerkin eigenproblem, and the Mathieu solve
by its root scan, which only roots kept from an earlier solve of the same shape avoid. A
further spot on a solved Mathieu basis costs up to $0.07$ seconds, against less than a
millisecond on a stored grid. The vegas require
four new solves because a volatility changes the eigenbasis, while rho reuses it. The
spectral method also gives only the vegas at a barrier that moves with the covariance
for the Mahalanobis basket, which differ from the vegas of the fixed contract. The
Fourier--Galerkin
expansion converges algebraically when the assets are correlated, so a strongly
correlated contract on a large rectangle, such as the spread call, needs thousands of
modes for errors below $0.1\%$, and the production mode counts leave differences of
$0.0030\%$ to $0.082\%$ from the reference on the rectangle. Short maturities are
harder still: the number of modes needed grows roughly like $1/\tau$, and the production
bases are set for $\tau \ge T/4$ on the curved barriers and for $\tau = T$ on the
rectangles.
The evaluation of the Mathieu series at new spots is written in Python and evaluates one
point at a time; a compiled evaluator would lower that cost, but no such figure is
claimed here.

The verification results carry a lesson beyond this pricer. The first holdout failed by
$2.35\%$ while every internal gate passed, and Remark~\ref{cor:residual} shows why no
residual test could have caught it: for an expansion that is a pointwise solution the
residual tests the basis and the Greeks and is blind to the coefficients. Conversely, the Fourier
contracts return large residuals and correct prices, because their residual measures the
Galerkin approximation of the operator rather than the pricing error. In both cases an
internal diagnostic inherits the assumptions of the representation it tests. Internal
checks that do see the projection exist: under the unweighted fit the price moves by
about $1\%$ between the two columns of Table~\ref{tab:measure}, which a convergence
check in the number of modes would have flagged. An external benchmark on data that
played no part in the tuning remains the most direct way to separate a correct pipeline
from a self-consistent one.

The construction also has limits. The reduction to the heat equation requires constant
coefficients. The barrier
is monitored continuously, and discretely monitored contracts need a continuity
correction such as the barrier shift of \citet{broadie1997}, which is not evaluated
here; exercise is European. Finally, the number of assets is two. Three assets on an
ellipsoidal barrier lead to ellipsoidal coordinates, in which the Helmholtz equation
still separates \citep{morse1953}, but into equations coupled through two separation
constants rather than one, so the construction of Section~\ref{sec:mathieu} does not
carry over directly.

\section{Conclusion}
\label{sec:conclusion}

Once the two-asset Black--Scholes equation is reduced to the heat equation, the shape
of the transformed survival region selects the eigenfunction family: Fourier--Galerkin
modes on rectangles, Bessel modes on discs and Mathieu modes on ellipses. On six
contracts across these geometries the resulting prices agree with Monte Carlo to within
$0.06\%$ and three standard errors and, on the curved barriers, with second-order finite
differences to within $0.002\%$. The spot Greeks follow from the same modal sum, and on
the curvilinear bases they satisfy the pricing equation to $10^{-7}$ or better. On the
rectangles the gammas converge slowly, up to $8\%$ from the finite-difference values
(Section~\ref{sec:refinement}). At matched accuracy the method is not uniformly faster than finite differences; its value
lies in the exact dependence on time, in cheap revaluation for new payoffs on a fixed
barrier, and in an independent check whose errors arise differently from those of a
grid.

The elliptic case needs two numerical ingredients, Mathieu functions built from their
tridiagonal recurrence and a payoff projection weighted by the Jacobian of elliptic
coordinates; with both, two
sealed holdouts agree with the finite-difference reference to $0.003\%$. The PDE residual
checks the eigenfunctions and Greeks of the Mathieu and Bessel expansions, which are
pointwise solutions, but is blind to their coefficients, and it is not a reliable test of
the Fourier expansion, which is a Galerkin solution. This is why the external
benchmarks and the sealed holdouts are part of the method rather than an addition to
it.

\subsection*{Reproducibility}

The code, configurations, sealed-holdout definitions and evaluation records, and the
scripts behind every table and figure with their output data, are available at
\url{https://github.com/AlvinYadav/Spectral-Two-Asset-Knockout}, release \texttt{v1.0}, archived at \doi{10.5281/zenodo.24251333};
its \texttt{README} maps each table and figure to its script. All measurements were made
with Python 3.11.9, NumPy 2.4.2 and SciPy 1.17.1, pinned in the repository, on an Apple M1
laptop with 8\,GB of memory under macOS 26.5, using Apple's Accelerate library with one
thread for the timings of Section~\ref{sec:cost} and its default threading elsewhere.
Five of the twenty Monte Carlo runs per contract are stored validation runs of the same
code; the other fifteen were made for this paper. The sealed holdout files and their
evaluation records are listed with their SHA-256 digests, dates and commits in
\texttt{validation/HOLDOUT\_SEALS.md}; the history of the development repository is
available from the authors on request.

\subsection*{Acknowledgements}

The authors thank Ulrich Kleinekathöfer for advice on the choice of numerical methods.
A.~Y. thanks Prabhas K.\ Yadav and Anton Köhler of the University of Tübingen for their
supervision; their project on the analytic element method (AEM) for contaminant
transport inspired this work.

\subsection*{AI declaration}

During the preparation of this work, versions of Claude Opus models (Anthropic) in
Claude Code were used to design scripts that run the required validation tests and
benchmark computations overnight or over extended periods, to refine
plots for visual purposes, to suggest the Jacobian-weighted payoff projection of
Section~\ref{sec:measure}, and to assist in the \LaTeX{} typesetting of the manuscript. After using these tools, the authors reviewed and edited the
content as needed and take full responsibility for the content of the publication.

\bibliographystyle{plainnat}
\bibliography{refs}

\appendix
\section{The Mathieu recurrence by symmetry class}
\label{app:mathieu}

Periodic solutions of the angular equation \eqref{eq:angular} separate into four classes
by parity and period. Each has its own Fourier expansion and its own three-term
recurrence, stated here in the normalisation of \citet[Ch.~28]{nist2010}, following
\citet{mclachlan1947}.

\paragraph{Even order, even functions.}
With $\mathrm{ce}_{2m}(\nu, q) = \sum_{r \ge 0} A_{2r}\cos(2r\nu)$, matching harmonics in
\eqref{eq:angular} gives
\begin{equation}
a\,A_0 = q\,A_2,
\qquad
(a - 4)\,A_2 = q\left(2A_0 + A_4\right),
\qquad
\left(a - 4r^2\right)A_{2r} = q\left(A_{2r-2} + A_{2r+2}\right),\ r \ge 2 .
\end{equation}
The factor of two in the second relation makes the coefficient matrix non-symmetric.
Substituting $\tilde A_0 = \sqrt{2}\,A_0$ symmetrises it, which is why this class alone
carries a $\sqrt{2}$ in its first off-diagonal entry in Table~\ref{tab:tridiag}.

\paragraph{Odd order, even functions.}
With $\mathrm{ce}_{2m+1}(\nu, q) = \sum_{r \ge 0} A_{2r+1}\cos\!\left((2r+1)\nu\right)$,
\begin{equation}
\left(a - 1 - q\right)A_1 = q\,A_3,
\qquad
\left(a - (2r+1)^2\right)A_{2r+1} = q\left(A_{2r-1} + A_{2r+3}\right),\ r \ge 1 .
\end{equation}

\paragraph{Odd order, odd functions.}
With $\mathrm{se}_{2m+1}(\nu, q) = \sum_{r \ge 0} B_{2r+1}\sin\!\left((2r+1)\nu\right)$,
\begin{equation}
\left(a - 1 + q\right)B_1 = q\,B_3,
\qquad
\left(a - (2r+1)^2\right)B_{2r+1} = q\left(B_{2r-1} + B_{2r+3}\right),\ r \ge 1 .
\end{equation}
The sign of $q$ in the first relation is the only difference from the preceding class,
and it is what separates $\mathrm{se}$ from $\mathrm{ce}$ at odd order.

\paragraph{Even order, odd functions.}
With $\mathrm{se}_{2m+2}(\nu, q) = \sum_{r \ge 0} B_{2r+2}\sin\!\left((2r+2)\nu\right)$,
\begin{equation}
\left(a - 4\right)B_2 = q\,B_4,
\qquad
\left(a - (2r+2)^2\right)B_{2r+2} = q\left(B_{2r} + B_{2r+4}\right),\ r \ge 1 .
\end{equation}

\paragraph{Matrix form.}
Each class is truncated at $K$ coefficients, indexed by $k = 0, \ldots, K-1$, and
becomes a real symmetric tridiagonal eigenproblem
$\mathbf{T}(q)\,\mathbf{a} = a_n(q)\,\mathbf{a}$ (with $b_n(q)$ in the odd classes) with
the entries of Table~\ref{tab:tridiag}. Because $\mathbf{T}$ is symmetric with strictly
positive off-diagonal entries for $q > 0$, its spectrum is simple by a standard result on
Jacobi matrices: the characteristic values of one class are distinct, and each computed
function is identified by its position in the ordered spectrum. Simplicity does not
separate characteristic values of different classes or roots of different radial
branches, and close eigenvalues can occur legitimately; the Gram check of
Section~\ref{sec:mathieu} guards against computed duplicates. The truncation order $K$
starts at $\max(2n_{\max} + 16, 32)$ and is doubled until the last coefficient of every
retained order falls below $10^{-15}$ times its largest, so it adapts to $q$ rather than
being set globally.

\begin{table}[H]
\centering
\caption{Symmetric tridiagonal form by symmetry class. The first diagonal or off-diagonal
entry is modified in three of the four cases, as derived above.}
\label{tab:tridiag}
\small
\setlength{\tabcolsep}{4.5pt}
\begin{tabular}{@{}lllll@{}}
\toprule
\textbf{Class} & \textbf{Functions} & \textbf{Coefficients} & \textbf{Diagonal $T_{kk}$} & \textbf{Off-diagonal $T_{k,k+1}$} \\
\midrule
Even, even & $\mathrm{ce}_{2m}$   & $\tilde A_0 = \sqrt{2}A_0, A_2, A_4, \ldots$ & $(2k)^2$ & $q$, with $T_{01} = \sqrt{2}\,q$ \\
Odd, even  & $\mathrm{ce}_{2m+1}$ & $A_1, A_3, A_5, \ldots$ & $(2k+1)^2$, $T_{00} = 1 + q$ & $q$ \\
Odd, odd   & $\mathrm{se}_{2m+1}$ & $B_1, B_3, B_5, \ldots$ & $(2k+1)^2$, $T_{00} = 1 - q$ & $q$ \\
Even, odd  & $\mathrm{se}_{2m+2}$ & $B_2, B_4, B_6, \ldots$ & $(2k+2)^2$ & $q$ \\
\bottomrule
\end{tabular}
\end{table}

\paragraph{Radial series.}
The radial functions are evaluated from the same coefficients by the Bessel-product
series of \citet[\S28.24]{nist2010} with $s = 0$,
\begin{align}
\mathrm{Ce}_{2m}(\mu, q) &\propto \sum_{k \ge 0} (-1)^k A_{2k}\,
  J_k(u_1)\, J_k(u_2), \\
\mathrm{Ce}_{2m+1}(\mu, q) &\propto \sum_{k \ge 0} (-1)^k A_{2k+1}
  \big[J_k(u_1)\, J_{k+1}(u_2) + J_{k+1}(u_1)\, J_k(u_2)\big], \\
\mathrm{Se}_{2m+1}(\mu, q) &\propto \sum_{k \ge 0} (-1)^k B_{2k+1}
  \big[J_k(u_1)\, J_{k+1}(u_2) - J_{k+1}(u_1)\, J_k(u_2)\big], \\
\mathrm{Se}_{2m+2}(\mu, q) &\propto \sum_{k \ge 0} (-1)^k B_{2k+2}
  \big[J_k(u_1)\, J_{k+2}(u_2) - J_{k+2}(u_1)\, J_k(u_2)\big],
\end{align}
in the order of Table~\ref{tab:tridiag}, with the coefficients in the natural
normalisation (that is, with the rescaling of $A_0$ undone). The constants of
proportionality in \citet{nist2010} fix only the sign and scale of each function, which
are immaterial for pricing because every mode is normalised on the quadrature grid; the
scale used in the acceptance checks below is that of SciPy's modified Mathieu functions,
with which the small-$q$ cross-check compares absolute values. The arguments are
$u_1 = \sqrt{q}\,e^{-\mu}$ and $u_2 = \sqrt{q}\,e^{\mu}$, so $u_1 u_2 = q$ is
independent of $\mu$ and the terms do not grow like those of the cosh series. We do not
prove convergence of the product series here and rely instead on the acceptance checks.

\paragraph{Acceptance checks.}
The tridiagonal construction is accepted only against the tolerances of
Table~\ref{tab:certificates}, which are properties of the special functions alone and
are checked independently of any price. The derivatives in the equation residuals are
obtained by differentiating the Fourier and Bessel-product series term by term, not
from the equations being checked.

\begin{table}[H]
\centering
\caption{Acceptance tolerances for the tridiagonal Mathieu construction, orders $n \le 8$
of both families, at $q = 0.1, 0.5, 1, 5, 25, 50, 75, 99.5, 150$ and $400$. Radial
functions are in the scale of SciPy's \texttt{mathieu\_modcem1} and
\texttt{mathieu\_modsem1}. The same tolerances hold at every root and order of the
production bases ($n \le 20$).}
\label{tab:certificates}
\footnotesize
\begin{tabular}{@{}lp{0.62\textwidth}r@{}}
\toprule
\textbf{Check} & \textbf{Quantity measured} & \textbf{Tolerance} \\
\midrule
Angular residual & Residual of \eqref{eq:angular} on $400$ points of $\nu$, relative to
  $\max_\nu|\mathrm{ce}_n|$ (or $|\mathrm{se}_n|$) & $< 10^{-11}$ \\
Orthonormality & $|\pi^{-1}\!\int_0^{2\pi} \mathrm{ce}_n\,\mathrm{ce}_m\, d\nu - \delta_{nm}|$,
  likewise for $\mathrm{se}_n$; trapezoidal rule, $2000$ points & $< 10^{-12}$ \\
Radial residual & Residual of \eqref{eq:radial} on $60$ points of $\mu \in [0.001, 1.37]$,
  relative to its larger term or absolute, whichever is smaller & $< 10^{-10}$ \\
Boundary residual & $|\mathrm{Ce}_n(\mu_0, q_{n,m})|$, $|\mathrm{Se}_n(\mu_0, q_{n,m})|$
  at the $165$ production roots (worst $7.8 \times 10^{-13}$) & $< 10^{-10}$ \\
Small-$q$ check & Values and first derivatives against SciPy at $\nu = 0.7$, $\mu = 0.6$,
  $q = 0.5$, $2$, $5$ & $< 10^{-8}$ \\
\bottomrule
\end{tabular}
\end{table}

\section{Sealed holdouts: parameters and gates}
\label{app:holdouts}

Table~\ref{tab:holdout-params} gives the three Mathieu holdouts. Holdout A is the
configuration sealed before tuning whose evaluation is described in
Section~\ref{sec:holdouts} and Table~\ref{tab:measure}; it was written as a copy of the Euclidean basket with the
volatility ordering reversed, which flips the orientation of the transformed ellipse, and
with asymmetric basket weights. Holdouts B and C were generated by a seeded design
(seed $20260716$, no redraws) after the construction of Section~\ref{sec:bases} had
been fixed, and evaluated once each; their configuration files were first committed on
17 July 2026 at 07:53 and the evaluation record at 08:13 the same day, as listed in
\texttt{validation/HOLDOUT\_SEALS.md} of the repository. All three have
$S_1^0 = S_2^0 = 100$, a Euclidean barrier $x_1^2 + x_2^2 \le R^2$, and the payoff
$(w_1 S_1 + w_2 S_2 - K)^+$.

\begin{table}[H]
\centering
\caption{Parameters of the sealed Mathieu holdouts; $e^2$ is the squared eccentricity of
the transformed ellipse.}
\label{tab:holdout-params}
\small
\setlength{\tabcolsep}{3.2pt}
\begin{tabular}{@{}lrrrrrrrrrr@{}}
\toprule
\textbf{Holdout} & $\sigma_1$ & $\sigma_2$ & $\rho$ & $r$ & $T$ & $K$ & $w_1$ & $w_2$ & $R$ & $e^2$ \\
\midrule
A & $0.25$   & $0.18$   & $0.35$    & $0.03$   & $0.75$   & $165$    & $0.7$    & $1.3$    & $0.55$   & $0.63$ \\
B & $0.1639$ & $0.3141$ & $-0.0625$ & $0.0448$ & $0.948$  & $203.1$  & $1.3026$ & $0.6974$ & $0.6229$ & $0.73$ \\
C & $0.1502$ & $0.2066$ & $0.0435$  & $0.047$  & $0.6266$ & $170.28$ & $1.3481$ & $0.6519$ & $0.4986$ & $0.47$ \\
\bottomrule
\end{tabular}
\end{table}

Each holdout is evaluated against the following six gates, which were fixed before the
first holdout was evaluated and applied unchanged to all three. The Monte Carlo price
uses $2 \times 10^6$ bridge-corrected paths with $500$ steps, the deltas use common
random numbers with $5 \times 10^5$ paths, and the finite-difference solutions use the
$\xvec$-space solver of Remark~\ref{rem:xfd} with $N = 320$ and its half-resolution grid.

\begin{enumerate}\setlength\itemsep{2pt}
\item \emph{Basis conditioning.} The condition number of the Gram matrix of the retained
modes is below $10^4$. The Gram matrix is that of the unit-normalised modes on the
projection grid, weighted by the quadrature weights and the Jacobian, as in
\eqref{eq:galerkin}.
\item \emph{Price against Monte Carlo.} $|V_{\mathrm{spec}} - V_{\mathrm{MC}}| < 3$ SEM.
\item \emph{Price against finite differences.}
$|V_{\mathrm{spec}} - V_{320}| < \max\!\big(3\,|V_{320} - V_{160}|,\ 0.02\big)$, three
times the grid difference, with an absolute floor.
\item \emph{First delta.} $|\Delta_1^{\mathrm{spec}} - \Delta_1^{\mathrm{MC}}| /
|\Delta_1^{\mathrm{MC}}| < 30\%$, a documented sanity bound; the distance in standard
errors is reported alongside.
\item \emph{Second delta.} The same bound for $\Delta_2$.
\item \emph{Pointwise residual.} $\tilde r_{\mathrm{PDE}} < 10^{-5}$ for the Mathieu and
Bessel bases (Remark~\ref{cor:residual}).
\end{enumerate}

With the construction described in Section~\ref{sec:holdouts}, holdout A passed gates 1
and 4 to 6 and failed gates 2 and 3, with the price $46.6$ standard errors from Monte
Carlo and $0.867$ from the
finite-difference solution; its deltas passed the sanity bound but differed from Monte
Carlo by $5.6\%$ and $2.3\%$. Holdouts B and C passed all six gates
(Table~\ref{tab:fresh-holdouts}).

\end{document}